\documentclass[aps,preprintnumbers,prl,reprint,superscriptaddress]{revtex4-2}
\usepackage{amsmath}
\usepackage{etoolbox}
\usepackage{array}
\usepackage{color}
\usepackage{float}
\usepackage{graphicx}
\usepackage[normalem]{ulem}
\usepackage{newtxtext}
\usepackage{newtxmath}
\usepackage{dsfont}
\usepackage{bm}
\usepackage{enumitem}
\usepackage[caption=false]{subfig}
\usepackage{physics}
\usepackage{svg}
\usepackage{overpic}
\usepackage{verbatim}
\usepackage{siunitx}
\usepackage{hyperref}
\hypersetup{colorlinks=true,allcolors=blue}

\newcommand{\vuc}{V_{\rm u.c.}}

\newcommand{\energysymsq}[4]{\left( \frac{\varepsilon_{#1, #2}}{\varepsilon_{#3, #4}} + \frac{\varepsilon_{#3, #4}}{\varepsilon_{#1, #2}} + 2\right)}

\newcommand{\RBZ}{\mathrm{RBZ}}

\makeatletter
\newcommand\SMreferences{\gdef\@extra@b@citeb{@SM}}
\newcommand\SMbibstart{%
  \begingroup
  \def\@extra@b@citeb{@SM}%
  \immediate\write\@auxout{\gdef\string\@extra@binfo{@SM}}%
  \let\NAT@wroutMain\NAT@wrout
  \def\NAT@wrout##1{\NAT@wroutMain{S##1}}%
  \patchcmd{\NAT@bibsetnum}{\ref{LastBibItem}}{S\ref{LastSMBibItem}}{}{\errmessage{SM width patch failed}}%
  \patchcmd{\endthebibliography}{LastBibItem}{LastSMBibItem}{}{\errmessage{SM label patch failed}}%
}
\newcommand\SMbibend{%
  \immediate\write\@auxout{\gdef\string\@extra@binfo{}}%
  \endgroup
  \gdef\@extra@b@citeb{}%
}
\makeatother
\begin{document}
\title{Spinon plasmons in quantum spin ice}
\author{Marco Catapano}
\affiliation{Scuola Normale Superiore, Piazza dei Cavalieri 7, I-56126 Pisa,~Italy}
\affiliation{Dipartimento di Fisica dell'Universit\`a di Pisa, Largo Bruno Pontecorvo 3, I-56127 Pisa,~Italy}
\affiliation{TCM Group, Cavendish Laboratory, JJ Thomson Avenue, Cambridge CB3 0US, United Kingdom}
\author{Claudio Castelnovo}
\affiliation{TCM Group, Cavendish Laboratory, JJ Thomson Avenue, Cambridge CB3 0US, United Kingdom}
\author{Marco Polini}
\affiliation{Dipartimento di Fisica dell'Universit\`a di Pisa, Largo Bruno Pontecorvo 3, I-56127 Pisa,~Italy}
\begin{abstract}
In this work, we develop a linear response theory to study collective spinon modes in quantum spin ice (QSI) --- a paradigmatic example of spin liquid behaviour in three dimensions, exhibiting an emergent gauge symmetry, topological order and fractionalisation, characteristically framed in the language of emergent electromagnetism. 
Our work complements the current literature where spinons have been primarily addressed at the single-particle level. Using the gauge mean field theory framework, we show that spinons can exhibit sharply-dispersive long-wavelength collective oscillation modes, which we term `spinon plasmons'. We find that these excitations are gapped and fall well below the spinon continuum, thereby providing a potential smoking-gun signature for the experimental identification of QSI candidate materials. 
\end{abstract}
\maketitle
\begin{figure}[t]
    \centering
    \includegraphics[width=\columnwidth]{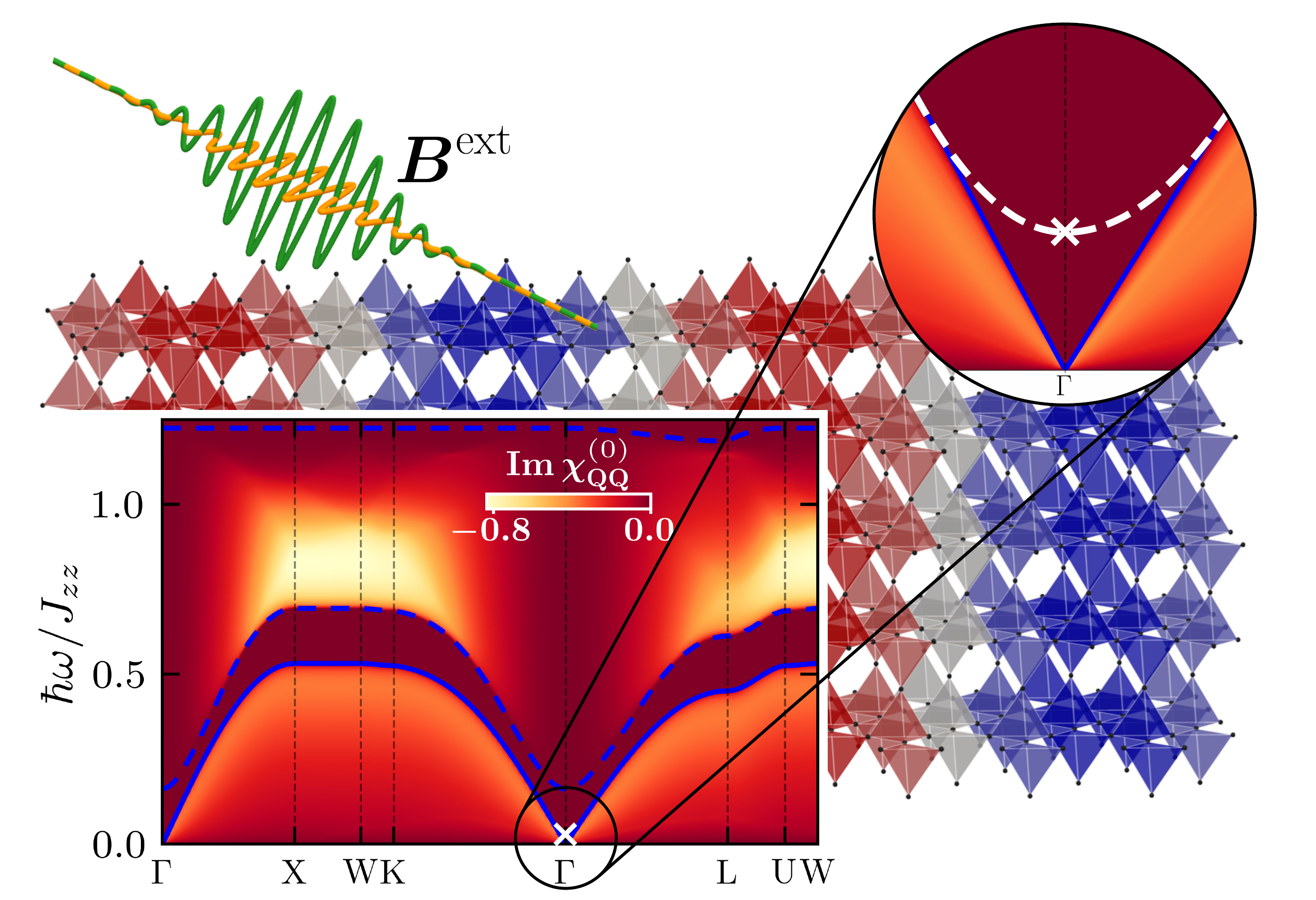}
    \caption{Visualization of spinon plasmon excitations in a pyrochlore lattice triggered by an incident electromagnetic wave (green and orange). As discussed in the main text, the magnetic component of the wave couples to spinons. The colour of the tetrahedra represents the spinon charge density oscillations across the lattice. Superimposed is the imaginary part of the spinon charge-charge response function $\Im \chi^{(0)}_{\rm QQ}({\bm q}, \omega)$ (in units of $(\vuc J_{zz})^{-1}$) along a high-symmetry path in the Brillouin zone, obtained using gauge mean field theory for a set of parameters in the $U(1)_0$ quantum spin ice phase ($\beta J_{zz} = 10, J_{\pm}/J_{zz} = 0.046, J_{z\pm} = 0$). See main text for an explanation of the parameters. The solid blue line marks the upper edge of the continuum of intraband transitions of thermally excited spinons and antispinons, while the dashed blue lines bound the pair creation and annihilation continuum. 
    At small wavevectors, the spinon plasmon (white dashed line in the inset) lies above the edge and is long lived. 
    }
    \label{fig:first_fig}
\end{figure}

{{\it Introduction}.}---
Spin ice~\cite{udagawa2021} is a paradigmatic example of spin liquid behaviour in three dimensions, exhibiting an emergent $U(1)$ symmetry and fractionalised topological excitations~\cite{castelnovo2012}. Its localised spin degrees of freedom form textures at low temperatures that resemble discretised field lines in electromagnetism. 
In classical spin ice (CSI) -- the only experimentally confirmed example of a spin liquid to date~\cite{Bramwell2009,Morris2009} -- the spins are large and the emergent $U(1)$ field description is quasistatic, with diffusive gapped point-like excitations that act as Coulombic charges~\cite{Ryzhkin2005,castelnovo2008,Jaubert2009,Hallen2022}. 
The presence of coherent quantum fluctuations in quantum spin ice (QSI) promotes a superposition of the $U(1)$ fields to form an emergent compact quantum electrodynamics (QED), encompassing dual electromagnetic fields, gapless photon excitations, and gapped dual charges. While a definitive experimental verification of QSI behaviour remains hitherto elusive, several promising candidate materials are currently under intense investigation (see e.g., Refs.~\onlinecite{Rau2019,smith2025} for recent reviews). 

The emergent electromagnetism in spin ice materials is expected to couple naturally to external (i.e.,~real) electromagnetic (EM) fields. The spins carry magnetic moments~\footnote{Not necessarily dipolar, see e.g., Refs.~\onlinecite{Rau2019,smith2025}.} which interact with external magnetic fields. Using the gauge theoretic convention where the spins are modelled as discrete electric field lines, and emergent fields are indicated by lower-case symbols $\bm{e}, \, \bm{b}$ while real fields by upper-case ones $\bm{E}, \, \bm{B}$, this interaction mediates a coupling between $\bm{B}$ and $\bm{e}$. Moreover, the emergent $\bm{b}$ field is allowed by symmetry to couple to the external $\bm{E}$. In general, other interactions may need to be accounted for as well, including Khomskii's electric dipoles~\cite{Khomskii2012} on the emergent $q_e$ charges ({\it spinons}) and possible surface effects that depend on atomic details of how a spin ice sample terminates (see e.g., Ref.~\onlinecite{Gautam2026}). 

One therefore expects both interesting fundamental questions as well as possible experimental signatures and applications deriving from the interplay of emergent electromagnetism in spin ice and real electromagnetic fields. This has been amply demonstrated in classical spin ice materials, in particular by experiments involving magnetisation dynamics, noise, susceptibility, and power spectral density~\cite{Ryzhkin2005,castelnovo2012,Bovo2013,Dusad2019,Goryca2021,Billington2025,Hallen2022}. 
In quantum spin ice, the interplay of real electromagnetism with the emergent QED remains an active area of investigation, with open questions of both fundamental as well as applied interest. As suggested by the several coupling possibilities discussed above, the most general scenario is difficult to model and challenging to investigate. 

Here we make the pragmatic simplification to consider only the coupling between $\bm{B}$ and $\bm{e}$ (assuming the latter to have a real magnetic dipolar nature), focusing on its leading order contribution in a multipole-expansion, namely the monopolar component of the emergent $\bm{e}$ field (the spinon charge): $\bm{B} q_e$~\footnote{Technically the coupling is between the external $\bm{B}$ and the local divergence of the magnetic dipole moments of the spins, $\tilde{q}_e$~\cite{castelnovo2008}, which is proportional to the emergent electric gauge charge $q_e$.}. 
For a recent discussion of a related treatment of the $\bm{E} q_m$ coupling of the dual emergent gauge charges $q_m$---oftentimes referred to as {\it visons}---see Ref.~\onlinecite{Koley2026}. 

Even within this approximation, modelling is not easy as one requires a dynamical description of the 
spinons. 
In CSI, they are understood to diffuse stochastically~\cite{Ryzhkin2005,Jaubert2009,Hallen2022}. In QSI we currently lack a general understanding and modelling of their dynamical behaviour~\cite{Udagawa2019,Stern2021}, which poses several challenges including the fact that their tight binding velocity may be significantly larger than the emergent speed of light~\cite{Pace2021,Morampudi2020}. 
In order to be able to make some headway on this complex problem, we make the pragmatic assumption of using gauge mean field theory (GMFT)~\cite{balents2011}. 

We derive a simple model to describe the coupling between an external magnetic field and spinons within the GMFT framework.
This serves as starting point to develop a linear response theory~\cite{giuliani2005} for QSI, employing the random phase approximation (RPA) to determine the collective oscillation modes of the spinons. 
We call such modes \textit{spinon plasmons}, in analogy with ordinary electron plasmons~\cite{maier2007}.

We find a sharp response in the long-wavelength limit, indicating that spinon plasmons undergo negligible damping in QSI. Within the simplicity of our approximate description, we verify that---upon choosing experimentally-relevant QSI parameters---there is a broad range of wavevectors over which our findings apply and spinon plasmons occur. Finally, we speculate on possible experimental settings where these modes play a role and may be directly accessed. 
Our results may be relevant in the quest to finally discover QSI in actual materials, as they point to a potential smoking-gun signature for experimental detection. 
%
%

{{\it Collective modes in quantum spin ice}.}---
In general, studying how QSI couples to real EM fields 
requires coupling Maxwell equations to the matter degrees of freedom via suitable constitutive relations. This approach is necessary to find {\it spinon plasmon polaritons}, i.e.,~hybrid quasiparticles formed by spinon plasmons and photons. If one is interested in the non-retarded ($c\to \infty$) limit where polaritons lie away from the light cone---which is the most interesting regime enabling compression of EM energy below the diffraction limit---one can use a fully quantum mechanical approach. This consists in the well-established framework of Kubo's linear response formalism~\cite{giuliani2005} combined with the GMFT description of QSI~\cite{balents2011}. In particular, given the Coulombic nature of spinon-spinon interactions, we utilize the RPA~\cite{giuliani2005}. This approximation is well-known to yield accurate results for the long-wavelength collective modes of quantum many-particle systems with long-range inter-particle interactions. The RPA has been used in a wide variety of physical problems with this common thread, from calculating plasmons in metals~\cite{giuliani2005,maier2007}, semiconductors~\cite{giuliani2005,maier2007}, and atomically thin crystals~\cite{Grigorenko2012} to estimating the superfluid stiffness of anyon superconductors~\cite{fetter1989,fetter1991}. In a quantum field theoretic language~\cite{atlandsimmons}, RPA theory is equivalent to including Gaussian fluctuations around the GMFT ground state.

The starting point of our analysis is the most general nearest-neighbour exchange Hamiltonian on the {\it pyrochlore} lattice (see Sec.~\ref{app:pyrochlore_lattice} of the Supplemental Material~\cite{SM}):
\begin{equation}
    \begin{split}
    H = &\sum_{\langle ij\rangle} \Big\{
    J_{zz} S_{i}^{z}S_{j}^{z}
    - J_{\pm} \left( S_{i}^{+} S_{j}^{-} + S_{i}^{-} S_{j}^{+} \right)\\
    &+ J_{\pm \pm} \left( \gamma_{i j} S_{i}^{+} S_{j}^{+}
    + \gamma^{*}_{i j} S_{i}^{-} S_{j}^{-} \right)\\
    &- J_{z \pm} \left[S_{i}^{z} \left(
    \gamma^{*}_{i j} S_{j}^{+}
    + \gamma_{i j} S_{j}^{-} \right) + i \leftrightarrow j \right]
    \Big\} ~,
    \end{split}
\label{eq:generalH}
\end{equation}
where $\bm{S}_i$ is the spin operator at site $i$, $\gamma_{i j}$ are constant matrice given in Sec.~\ref{app:GMFT_Hamiltonian} of the Supplemental Material~\cite{SM}, and the sum runs over nearest neighbours. In this work, we consider for the sake of simplicity the case in which $J_{\pm\pm} = 0$. We focus hereafter on the $U(1)_0$ QSI phase ($J_\pm > 0$), and calculations for the $U(1)_\pi$ QSI phase~\cite{lee2012} ($J_\pm < 0$) are presented in the End Matter. 

In GMFT, the spinon Hamiltonian reduces to a deceivingly simple tight-binding model, 
\begin{equation}
    H^{\rm MF}_{\Phi} = \sum_{\bm{k}, \eta \in \{\rm{I,II}\}, t \in \{\pm 1\}}
    \varepsilon_{\bm{k}, \eta} \left[c^{\dagger}_{\bm{k}, \eta, t}  c_{\bm{k}, \eta, t} + \frac{1}{2} \right]~,
\end{equation}
where $\varepsilon_{\bm{k}, \eta}$ is the dispersion relation of the spinon created by the {\it bosonic} operator $c^{\dagger}_{\bm{k}, \eta, t}$ with momentum $\bm{k}$. 
The bands are labeled by two indices: (i) $\eta$, which is associated with the sublattices of the diamond lattice, and (ii) $t\in\{\pm1\}$, which specifies the spinon charge of the excitation. For each $\eta$, the bands with $t=+1$ and $t=-1$ are degenerate. 
In this formulation, details of the original QSI system enter via the dispersion $\varepsilon_{\bm{k}, \eta}$, which is obtained self-consistently as a function of two parameters $\theta$ and $\lambda$. 
Their tuning spans the QSI phase diagram as a function of $J_\pm/J_{zz}$ and $J_{z\pm}/J_{zz}$---see Sec.~\ref{app:GMFT_Hamiltonian} of the Supplemental Material~\cite{SM}, where we reproduce for convenience a summary of the original derivation presented in Ref.~\onlinecite{balents2011}. Unlike the original derivation, we adopt a Hamiltonian approach, allowing us to obtain a description of the single-particle excitations above the ground state. 
Furthermore, to ensure good agreement with the CSI limit $J_{\pm} \rightarrow 0$, we fix the global constraint on the rotor variables following the approach of Ref.~\onlinecite{desrochers2023}. As a result, $J_{\pm}/J_{zz}$ and $J_{z\pm}/J_{zz}$ in our phase diagram are $4$ times smaller than in Ref.~\onlinecite{balents2011}.

Depending on the values of the parameters $\theta$ and $\lambda$, four distinct phases arise within this formalism. A value of $\theta = 0$ implies degenerate bands and the absence of global magnetization, whereas $\theta \neq 0$ yields a net magnetization along the global $x$-axis. 
The condition $\lambda = \lambda_{\rm min}$ corresponds to spinon condensation, analogous to standard Bose-Einstein condensation. It renders the lower band gapless and induces a staggered magnetization in the plane perpendicular to the local $z$-axis. 
Combining these two parameters, four phases emerge: quantum spin liquid (QSL, $\theta = 0$ and $\lambda > \lambda_{\rm min}$), antiferromagnet (AFM, $\theta = 0$ and $\lambda = \lambda_{\rm min}$), Coulomb ferromagnet (CFM, $\theta \neq 0$ and $\lambda > \lambda_{\rm min}$) and ferromagnet (FM, $\theta \neq 0$ and $\lambda = \lambda_{\rm min}$). The full phase diagram is shown for completeness in Fig.~\ref{fig:GMFT_phase_diagram} of the Supplemental Material~\cite{SM}.

We now formulate a microscopic model describing the interaction between spinons and external electromagnetic fields. This is of fundamental importance, as it identifies the response function required to determine the collective modes of oscillation. While the formalism described below applies throughout the phase diagram, the collective modes we are interested in are significant in phases where spinons do not condense, i.e., the QSL and CFM phases. In the main text we focus on the former. Results about the latter are presented in the End Matter.

Starting from the physical spin operator $\bm{S}_i$ on the $i$-th site of the pyrochlore lattice, the associated magnetic moment is given by $m^{\alpha}_i = \sum_{\beta} g_{\alpha \beta} S^{\beta}_i$, where $g_{\alpha \beta}$ are the components of the Landé $g$-tensor. In this work we focus on strongly anisotropic systems where $g_{zz}$ is dominant~\cite{udagawa2021}. 
Consequently, we can write the interaction Hamiltonian $H_I$ of these magnetic moments with an external magnetic field $\bm{B}^{\rm ext}$ as
\begin{equation}
    H_{I} = - \sum_{i} \bm{B}^{\rm ext}_{i} \cdot \bm{m}_{i}
    \approx - g_{zz} \sum_{i} \left( \bm{B}^{\rm ext}_{i} \cdot \bm{\hat{z}}_{i} \right) S^z_{i} ~,
\end{equation}
where the sum runs over all pyrochlore lattice sites $i$.
Assuming that the external magnetic field originates from sources located entirely outside the spin ice sample, we can set $\bm{B}^{\rm ext} = \mu_0 \bm{H}^{\rm ext}$ within the region of interest, where $\bm{H}$ denotes the macroscopic H-field. 
Furthermore, in the non-retarded limit ($c \rightarrow \infty$) the fourth Maxwell equation dictates that $\nabla \times \bm{H}^{\rm ext} = 0$, provided there are no free currents inside the material. We can therefore define a magnetic scalar potential $\varphi^{\rm ext}$ such that $\bm{H}^{\rm ext} = - \nabla \varphi^{\rm ext}$, which yields
\begin{equation}
    H_{I} \approx \mu_0 g_{zz} \sum_{i} \partial_z \varphi^{\rm ext}_{i} \, S^z_{i} ~.
\end{equation}
In the long-wavelength limit, the external potential varies slowly over the scale of a unit cell. Therefore, we can approximate the spatial derivative using finite differences between adjacent diamond lattice sites. After a change of variables, we obtain
\begin{equation}
H_I = \sum_{\bm{r} \in \rm{I}, \rm{II}} V^{\rm ext}_{\bm r} Q_{\bm r}~,
\end{equation}
where $V^{\rm ext}_{\bm r} = - \frac{\mu_0 g_{zz}}{a_{\rm d}} \varphi^{\rm ext}_{\bm r}$, $a_{\rm d}$ is the distance between nearest-neighbouring sites on the diamond lattice, and the sum runs over all diamond lattice sites $\bm{r}$. Here, $Q_{\bm r}$ denotes the spinon charge operator at site $\bm{r}$. It is defined as the sum of the local $z$-components of the spins on the tetrahedron centred at $\bm{r}$, with the overall sign determined by the sublattice of $\bm{r}$ (see Sec.~\ref{app:GMFT_Hamiltonian} of the Supplemental Material~\cite{SM}).

The Hamiltonian derived above demonstrates that the spinon charge couples linearly to the external scalar potential.
Note that this behaviour is analogous to electronic systems, in which the electron density couples linearly to the electric scalar potential.

Our goal is to determine the conditions under which self-sustaining spinon charge oscillations, i.e.,~spinon plasmons, can emerge in QSI. Within the framework of linear response theory~\cite{giuliani2005}, the induced spinon charge fluctuation $\delta Q(\bm{r}, \omega)$ due to an applied external potential $V^{\rm ext}$ is determined by the charge-charge response function $\chi_{Q_{\bm r} Q_{\bm{r}'}} (\omega) \equiv \chi_{\rm QQ} (\bm{r}, \bm{r}', \omega)$.
To account for spinon-spinon interactions, we introduce the proper response function $\tilde{\chi}_{\rm QQ}$, which describes the system's response to the {\it screened potential}~\cite{giuliani2005}, i.e.,~the sum of the external potential and the induced potential $V^{\rm ind}$ generated by the charge fluctuation:
\begin{equation}\label{eq:charge_real_space}
    \delta Q(\bm{r}, \omega) = \sum_{\bm{r}' \in \rm{I}, \rm{II}} \tilde{\chi}_{\rm QQ} (\bm{r}, \bm{r}', \omega) \left[ V^{\rm ext}_{\bm{r}'} (\omega) + V^{\rm ind}_{\bm{r}'} (\omega) \right]~.
\end{equation}
In the RPA~\cite{giuliani2005}, the proper response function $\tilde{\chi}_{\rm QQ}$ is approximated by the response function of a suitable non-interacting reference system. In our case, we approximate $\tilde{\chi}_{\rm QQ}$ with the noninteracting GMFT response $\chi^{(0)}_{\rm QQ}$. As shown in Sec.~\ref{app:QQ_resp_func} of the Supplemental Material~\cite{SM}, this can be expressed in momentum space as
\begin{equation}
\chi^{(0)}_{\rm QQ}(\bm{r} \in \eta, \bm{r}' \in \eta', \omega) = \frac{V_{\rm u.c.}}{N} \sum_{\bm{q}} \chi^{(0)}_{\eta \eta'}(\bm{q}, \omega)  e^{i \bm{q} \cdot (\bm{r} - \bm{r}')}~,
\end{equation}
where $\chi^{(0)}_{\eta \eta'}(\bm{q}, \omega)$ is the sublattice-resolved momentum-space response function, $\vuc$ is the volume of the real-space unit cell, and $N$ is the number of unit cells.

Denoting the interaction energy between two unit-charge spinons located at $\bm{r}$ and $\bm{r}'$ as $v(\bm{r} - \bm{r}')$, the induced potential takes the form
\begin{equation}
    V^{\rm ind}_{\bm r} (\omega) = \sum_{\bm{r}' \in \rm{I}, \rm{II}} v(\bm{r} - \bm{r}') \delta Q(\bm{r}', \omega)~.
\end{equation}
Although a rigorous microscopic derivation of the interaction potential is beyond the scope of this work, spinons are generally expected to interact via an emergent Coulomb potential with an emergent charge $q_e$~\cite{Pace2021}, at least in the long-wavelength limit $|\bm{q}|a \ll 1$, where $a$ is the lattice constant of the pyrochlore lattice.
A rough estimate from Ref.~\onlinecite{Pace2021} yields
\begin{equation}
    \frac{q_e^2}{J_{zz} \, a} \approx 0.46 
    \left(\frac{J_{\pm}}{J_{zz}}\right)^3 + 0.42 \left(\frac{J_{z\pm}}{J_{zz}}\right)^2 ~.
\end{equation}
Furthermore, in dipolar spin ice the interaction between magnetic moments gives rise to an effective Coulomb interaction with charge $\tilde{q}^2_e = \frac{\mu_0}{4\pi} (2 \mu/ a_{\rm d})^2$, where $\mu$ is the size of the magnetic moment associated with a spin~\cite{castelnovo2008} (for concreteness, we consider in the following a magnetic charge $\tilde{q}_e$ corresponding to a spin magnetic dipole moment $\mu = 1 \mu_B$).
Thus, the interaction potential in Fourier space is given by $v_{\bm q} = 4 \pi e^2_{\rm eff}/|\bm{q}|^2$, where $e_{\rm eff}^2 = q_e^2 + \tilde{q}^2_e$ is the total effective charge. 

To investigate the emergence of self-sustained oscillations, we set the external potential to zero, $V^{\rm ext}_{\bm{r}} (\omega) = 0$. Transforming Eq.~\eqref{eq:charge_real_space} into momentum space yields a homogeneous system of two linear equations for the charge fluctuations $\delta Q_\eta (\bm{q}, \omega)$ (one per sublattice). This system admits non-trivial solutions provided that
\begin{equation}\label{eq:coll_modes}
    1 - v_{\bm q} \chi^{(0)}_{\rm QQ} (\bm{q}, \omega) = 0~,
\end{equation}
where we have defined the sublattice-summed noninteracting GMFT response
\begin{equation}
\chi^{(0)}_{\rm QQ} (\bm{q}, \omega) \equiv \sum_{\eta, \eta'} \chi^{(0)}_{\eta \eta'} (\bm{q}, \omega)~.
\end{equation}
Within the RPA, the full charge response to the external potential is $\chi_{\rm QQ}=\chi^{(0)}_{\rm QQ}/[1-v_{\bm q}\chi^{(0)}_{\rm QQ}]$. Its poles therefore satisfy Eq.~\eqref{eq:coll_modes}.
%
%

{{\it Spinon plasmons}.}---Given that the Hamiltonian is diagonalized in terms of single-particle operators, the momentum-space response function can be expressed in terms of the matrix elements of the charge operator~\cite{giuliani2005}. We find
\begin{align}\label{eq:total_chi_QQ}
\chi^{(0)}_{\rm QQ}(\bm{q}, \omega) &=
\frac{1}{4 N V_{\rm u.c.}} \sum_{\bm{k}, \eta_1, \eta_2}\frac{n_{\bm{k}, \eta_1} - n_{\bm{k} + \bm{q}, \eta_2}}{\hbar \omega + \varepsilon_{\bm{k}, \eta_1} - \varepsilon_{\bm{k} + \bm{q}, \eta_2} + i \epsilon} \nonumber\\
&\hspace{-3.5em}\times \energysymsq{\bm{k}}{\eta_1}{\bm{k} + \bm{q}}{\eta_2} D_{\eta_1 \eta_2}^{\bm{k}, \bm{k} + \bm{q}}
+ \chi_{\rm QQ}^{(0), \rm{pair}} (\bm{q}, \omega) \, ,
\end{align}
where $n_{\bm{k}, \eta} \equiv n(\varepsilon_{\bm{k}, \eta})$ is the occupation number,  $D_{\eta_1 \eta_2}^{\bm{k}, \bm{k} + \bm{q}}$ is a coefficient defined in Sec.~\ref{app:QQ_resp_func} of the Supplemental Material~\cite{SM}, and the limit $\epsilon \rightarrow 0^+$ is implicit. 
The term $\chi_{\rm QQ}^{(0), \rm{pair}}$ describes the virtual creation and annihilation of spinon--antispinon pairs, and it is nonzero even at $T = 0$. 
Its poles lie above the pair-creation threshold, far above the spinon plasmon frequencies found below, giving rise to an effective background dielectric constant $\epsilon_{\rm b} \simeq 1$ (see Sec.~\ref{app:QQ_resp_func} of the Supplemental Material~\cite{SM}). It renormalizes the spinon plasmon frequency by $1/\sqrt{\epsilon_{\rm b}}$, and we simply omit it in the following discussion. 

Since in our GMFT construction we adopt spinon creation and annihilation operators obeying bosonic commutation relations, we correspondingly consider bosonic statistics:
\begin{equation}
    n_{\bm{k}, \eta} = \frac{1}{e^{\beta \varepsilon_{\bm{k}, \eta}} - 1} ~.
\end{equation}
Note that this differs from the standard theory of electron plasmons, in which the charge carriers are fermionic. However, since we work in the dilute limit, the difference in statistics has a negligible effect on our results.

To proceed analytically, we evaluate the noninteracting response in the high-frequency limit $\hbar \omega \gg \max_{\bm{k}, \eta_1, \eta_2}\{\varepsilon_{\bm{k}, \eta_1} - \varepsilon_{\bm{k} + \bm{q}, \eta_2}\}$ and in the long-wavelength limit $|\bm{q}|a \ll 1$. Owing to the inversion symmetry and standard properties of linear response functions, we have $\chi^{(0)}_{\rm QQ} (\bm{q}, -\omega) = \left[\chi^{(0)}_{\rm QQ} (\bm{q}, \omega)\right]^*$, meaning that the leading term in the high-frequency expansion is $\mathcal{O}(\omega^{-2})$. We find
\begin{equation}\label{eq:HFE}
\chi^{(0)}_{\rm QQ} (\bm{q}, \omega) \approx \frac{1}{\hbar^2 \omega^2} \sum_{\alpha, \beta} M_{\alpha \beta} q_\alpha q_\beta~,
\end{equation}
where we introduced the first-moment matrix $M_{\alpha \beta} = M^{\rm intra}_{\alpha \beta} + M^{\rm inter}_{\alpha \beta}$ ($\alpha,\beta = x,y,z$), with intraband and interband contributions given by
\begin{align}
    M^{\rm intra}_{\alpha \beta} &= -\frac{2}{N V_{\rm u.c.}} \sum_{\bm{k}, \eta} 
    n'_{\bm{k}, \eta} \, \partial_{\alpha}\varepsilon_{\bm{k}, \eta} \, \partial_{\beta}\varepsilon_{\bm{k}, \eta} \,, \label{eq:M_intra}\\
    M^{\rm inter}_{\alpha \beta} &= - \frac{1}{N V_{\rm u.c.}} \sum_{\bm{k}}
    (n_{\bm{k}, \rm{I}} - n_{\bm{k}, \rm{II}}) (\varepsilon_{\bm{k}, \rm{I}} - \varepsilon_{\bm{k}, \rm{II}}) \nonumber\\
    &\times \energysymsq{\bm{k}}{\rm{I}}{\bm{k}}{\rm{II}} g^{(0)}_{\alpha \beta} (\bm{k})~. \label{eq:M_inter}
\end{align}
Here $\beta = (k_{\rm B} T)^{-1}$ is the inverse temperature, $n'(\varepsilon)$ is the derivative of the occupation number, $\partial_\alpha$ denotes the partial derivative with respect to $k_\alpha$, and $g^{(0)}_{\alpha \beta} (\bm{k})$ is the sublattice-coherence contribution to the quantum metric tensor~\cite{provost1980}, defined in Sec.~\ref{app:QGT} of the End Matter. Note that, in the case of degenerate spinon bands, such as in the QSL phase, we trivially have $M^{\rm inter}_{\alpha \beta} = 0$.
On the other hand, interband contributions---and therefore the quantum metric tensor---play a role in the spinon plasmons of the $U(1)_\pi$ QSI and the CFM phases, as discussed in the End Matter.

In the QSL phase, one can show that the symmetry group $O_h$ of the diamond lattice constrains the matrix to a scalar multiple of the identity, $M_{\alpha \beta} = M_{xx} \delta_{\alpha \beta}$. 
From Eq.~\eqref{eq:coll_modes}, we conclude that the long-wavelength limit of the spinon plasmon dispersion is
\begin{equation}\label{eq:isotropic_QSL_plasma_frequency}
    \hbar \Omega_{\rm sp} = \sqrt{4 \pi e_{\rm eff}^2 M_{xx}} ~,
\end{equation}

In the low-temperature limit where $k_{\rm B} T$ is much smaller than the spinon gap $\Delta$ and the bandwidth $W$ (shown in Fig.~\ref{fig:GMFT_gap_bandwidth} of the Supplemental Material~\cite{SM}), only spinons close to the band minimum ($\bm{k} = {\bm 0}$) are thermally activated. Consequently, the spinon plasmon frequency can be approximated as
\begin{equation}\label{eq:Omega_sp_low_T}
    \Omega_{\rm sp}^2 = \frac{4 \pi e^2_{\rm eff} n(T)}{m_{\rm eff}}~,
\end{equation}
where $n(T)$ is the total number density of thermally excited spinons, summed over both charge sectors $t=\pm1$, and $m_{\rm eff} = 2\hbar^2\Delta/(J_{zz}J_{\pm}a^2)$ is their effective mass, obtained by expanding the spinon dispersion around the band minimum as $\varepsilon_{\bm k} \approx \Delta + \hbar^2 k^2 / 2 m_{\rm eff}$. Eq.~\eqref{eq:Omega_sp_low_T} has indeed the same form as the equivalent quantity derived for the dual gauge charges, namely the visons $q_m$, in Ref.~\onlinecite{Koley2026}. 

Eq.~(\ref{eq:Omega_sp_low_T}) is the expected ${\bm q}={\bm 0}$ result~\cite{giuliani2005} for a gas of Coulomb-interacting charges with {\it parabolic} energy dispersion. In a Galilean-invariant electron gas, the charge current is proportional to the conserved total momentum, which protects the long-wavelength plasma frequency from many-body renormalization beyond RPA~\cite{[{See, for example, }][{ and references therein to earlier work.}]Abedinpour2011}. In the QSL, the two spinon charge sectors carry opposite charges, so their charge current is proportional to the difference between their momenta. Collisions can change this difference while conserving total momentum. Thus, even in the parabolic limit, momentum conservation alone does not protect Eq.~\eqref{eq:Omega_sp_low_T} against interaction corrections. 

\begin{figure}[t]
    \centering
    \includegraphics[width=\columnwidth]{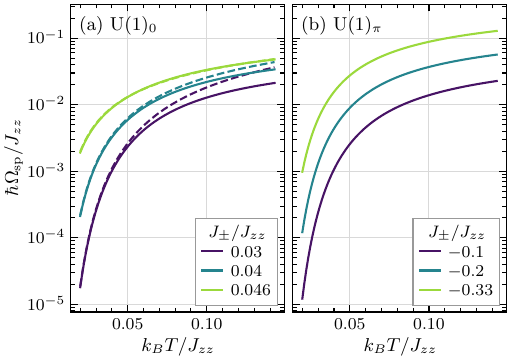}
    \caption{(a) Spinon plasmon frequency in the $U(1)_0$ QSL phase as a function of temperature for several values of $J_{\pm}$. The dashed line represents the low-temperature approximation $k_{\rm B} T \ll \Delta, W$---see Eq.~\eqref{eq:Omega_sp_low_T}. Comparing with Fig.~\ref{fig:GMFT_gap_bandwidth}, the approximation is more robust for higher values of $J_{\pm}/J_{zz}$, for which the bandwidth is larger.
    (b) Spinon plasmon frequency for some $J_{\pm}$ values in the $U(1)_\pi$ QSI phase.}
    \label{fig:omegap_temp}
\end{figure}

Our approach allows us to go beyond the low-$T$ approximation since we take into account the whole spinon band. The same RPA approach also allows us to go beyond the $\bm{q}\to\bm{0}$ plasma frequency and determine how the mode disperses at small but finite wavevector by retaining the next term in the high-frequency expansion of Eq.~\eqref{eq:HFE}. Throughout the $U(1)_0$ QSL parameter range explored in Fig.~\ref{fig:omegap_temp}, we find $\hbar\Omega_{\rm sp}/J_{zz}\lesssim 0.05$, whereas one can access values as large as $\hbar\Omega_{\rm sp}/J_{zz}\sim 0.13$ in the $U(1)_\pi$ QSI phase, as demonstrated in the End Matter. 
The third frequency moment gives the dominant contribution to the $q^2$ correction to the spinon plasmon frequency, and we obtain the long-wavelength dispersion shown in Fig.~\ref{fig:first_fig}:
\begin{equation}\label{eq:omega_sp_dispersion}
    \omega_{\rm sp}(\bm{q}) = \Omega_{\rm sp} \left[1 + \frac{M_4^{(3)}(\hat{\bm{q}})}{2 M_{xx}} \left(\frac{q}{\hbar \Omega_{\rm sp}} \right)^2 \right]~,
\end{equation}
where the definition of $M_4^{(3)}(\hat{\bm{q}})$ and the derivation are given in Sec.~\ref{app:sp_corrections} of the Supplemental Material~\cite{SM}. The angular dependence of $M_4^{(3)}(\hat{\bm{q}})$ on $\hat{\bm q}=\bm{q}/|{\bm q}|$ reflects the cubic symmetry of the diamond lattice.

We now comment on the lifetime of spinon plasmons. Landau damping can occur when the plasmon energy matches that of an allowed intraband transition at the same wavevector~\cite{giuliani2005}. In the QSL phase, the energy transferred in an intraband transition is $\varepsilon_{\bm{k}+\bm{q}}-\varepsilon_{\bm{k}}$. The upper edge of this continuum therefore vanishes as $|\bm{q}|\to0$, whereas the spinon plasmon frequency approaches a finite value $\Omega_{\rm sp}$ at fixed nonzero temperature. The long-wavelength mode thus lies outside the continuum and is free of Landau damping within the present approximation, as illustrated in Fig.~\ref{fig:first_fig}. 

We also verify that the non-retarded $\Omega_{\rm sp}/c \ll |\bm{q}|$ limit and the high-frequency $\hbar \Omega_{\rm sp} \gg \bm{q} \cdot \nabla \varepsilon \sim |\bm{q}| a J_{\pm}$ limits can be satisfied simultaneously (notice that the latter implies the long-wavelength limit $|\bm{q}|a \ll 1$ for $\hbar \Omega_{\rm sp}/J_{\pm} < 1$). 
Taking $J_{zz}/k_{\rm B} = 1\,\mathrm{K}$, $J_{\pm}/J_{zz} = 0.046$ and $a = 10\,\mathring{\mathrm{A}}$, we get $\hbar c / a J_{\pm} \simeq 5 \times 10^{7}$, therefore providing a very broad window of validity for the wavevector $\bm{q}$.

We conclude this work by estimating the mode volume confinement $A_{\rm mode}$ enabled by our propagating spinon plasmon in the QSL phase. This quantity is defined by $A_{\rm mode}\equiv [\lambda_{\rm sp} (\omega)/\lambda_{\rm light} (\omega)]^3$ where $\lambda_{\rm sp} (\omega)=2\pi/q(\omega)$ is the wavelength of the spinon plasmon at a given frequency $\omega$ and $\lambda_{\rm light}= 2\pi c/\omega$ is the free-space wavelength at the same frequency. Taking $\bm{q} = q \bm{\hat{x}}$, $\beta J_{zz} = 10$ and $J_{\pm}/J_{zz} = 0.046$, we find the following mode volume confinement
\begin{equation}\label{eq:Amode}
A_{\rm mode} \approx \left[4 \times 10^{-8} \frac{\omega}{\Omega_{\rm sp}} \left(\frac{\omega}{\Omega_{\rm sp}} - 1\right)^{-1/2}\right]^{3}~.
\end{equation}
For $J_{zz}/k_{\rm B}=1~{\rm K}$, these parameters yield $\Omega_{\rm sp}/(2\pi)\simeq 0.7~{\rm GHz}$ and, at $\omega=1.1\,\Omega_{\rm sp}$, a confinement factor $A_{\rm mode}\simeq 2.7\times10^{-21}$. 

We performed an analogous analysis for the $U(1)_\pi$ phase of QSI, which we report in the End Matter.
In this phase, a $\pi$ flux threads each hexagonal plaquette of the pyrochlore lattice, doubling the unit cell and giving rise to two distinct spinon bands~\cite{lee2012,SM}.
Owing to stronger frustration, the $U(1)_\pi$ QSI remains stable up to larger values of $|J_{\pm}|$ than its $U(1)_0$ counterpart, affording a wider range of couplings.
Here, interband transitions yield $\Im \chi^{(0)}_{\rm QQ} (\bm{q}, \omega) \neq 0$ at finite frequencies, even in the long-wavelength limit, and the spinon plasmons are damped.
We find, however, that the damping is negligible compared with $\Omega_{\rm sp}$ and that the real part of the response is dominated by intraband transitions.
We show the resulting $\Omega_{\rm sp}$ in Fig.~\ref{fig:omegap_temp}, obtained by retaining only the intraband contribution and correcting for the small dielectric function $\epsilon_{\rm b} \lesssim 1.14$.

{{\it Summary and conclusions}.}---Our results suggest that QSI exhibits a sharp collective mode at frequency $\omega_{\rm sp}({\bm q})$ well below the threshold for spinon--antispinon pair creation ($\hbar \omega \sim J_{zz}$), and well above the gapless emergent photon dispersion (indeed $\omega_{\rm photon} \simeq c_s |\bm{q}| \ll \frac{\hbar c_s}{a J_{\pm}} \Omega_{\rm sp} \simeq 0.2 \Omega_{\rm sp}$, where the speed of emergent light is taken to be $c_s \simeq 1\,\mathrm{m/s}$). While a small but finite density $n(T)$ of spinons is needed to support the collective spinon plasmon mode (from the high-frequency limit it follows that $\Omega_{\rm sp} \to 0$ as $n(T)\to 0$), our results suggest that there is a reasonable temperature window to observe this phenomenon before entering the dense spinon regime above the pair-creation threshold (namely, experimentally realistic temperatures to ensure that $\omega_{\rm sp}({\bm q})$ is large enough to be measurable but sufficiently small compared to the pair-creation threshold). 

In typical QSI systems, the spinon gap is generally expected to be substantially larger than the vison gap. For this reason the vison plasmon studied in Ref.~\onlinecite{Koley2026} lives at temperatures too low for the spinon plasmon in our work to be appreciable. Vice versa, the latter lives in a regime where visons are dense and the vison plasmon results are not applicable. On general grounds, one therefore does not anticipate the two plasmons to coexist for a shared range of parameters and temperatures. We note however that this expectation could be circumvented, if the spinon chemical potential were to be tuned externally, as is the case e.g., in some iridate materials~\cite{Lefrancois2017}. 

Our calculations necessarily ignored several potentially important aspects. For example, the spinon plasmon mode lives within the emergent QED, with its photon and vison excitations~\cite{hermele2004}. However, a viable theoretical description of their interplay is not readily available in the current literature.
We also ignored noise and loss of phase coherence; temperature in our work merely controls the bosonic spinon population. An interesting open question for the future is to understand how susceptible this sharp mode may be to more realistic, noisy conditions. Note that, given a damping mechanism $\Gamma$, our formalism can readily incorporate it through Mermin's charge conserving approach~\cite{giuliani2005}, as shown in Sec.~\ref{app:response_function_damping} of the Supplemental Material~\cite{SM}.

Finally, we considered here dipolar QSI, and it will be interesting to see how our derivations may be adapted to other cases (e.g., quadrupolar or octupolar spin ice), relevant for promising QSI candidate materials (see e.g., Ref.~\onlinecite{smith2025}). 

Notwithstanding these caveats, it is interesting to speculate what the experimental repercussions of our findings may be. The spinon plasmon mode could be accessed by inelastic response measurements, or via EM response in cavity settings. The observation of a sharp response below the spinon continuum, and away from the photon light cone, could then be considered a signature of QSL behaviour at finite but small spinon density. 
Moreover, for the parameters and frequency considered below Eq.~\eqref{eq:Amode}, the free-space electromagnetic wavelength is about $39~{\rm cm}$, whereas the spinon plasmon accumulates a full $2\pi$ of phase over just $54~{\rm nm}$. 
The combination of nanometre-scale wavelengths and gigahertz frequencies suggests a route to spinon plasmon detection using nitrogen-vacancy centres in diamond as local probes of the mode's oscillating magnetic field, in analogy with the detection of spin waves in conventional magnets~\cite{vanderSar2015,Casola2018}. Conversely, a possible application of driven spinon plasmons is the coherent manipulation of nearby solid-state spin qubits through nanoscale microwave magnetic fields~\cite{Lan2025,Chowdhury2026}. The predicted plasmon wavelength also suggests their use as a local radio-frequency source to excite nuclear spins, and a further route to spinon plasmon detection in zero-field NMR experiments~\cite{sala2012}.

{{\it Acknowledgements}.}---This work was supported in part by 
the Engineering and Physical Sciences Research Council (EPSRC) grant No.~EP/V062654/1 (C.C.) and by the European Union under grant agreement No. 101131579 - Exqiral (M.P.). Views and opinions expressed are however those of the
author(s) only and do not necessarily reflect those of the European Union or the European Commission. Neither the European Union nor the granting authority can
be held responsible for them. 
%
%
%

\clearpage
\section*{End Matter}
\setcounter{section}{0}
\renewcommand{\thesection}{\Alph{section}}
\counterwithin*{equation}{section}
\renewcommand{\theequation}{\thesection\arabic{equation}}
\renewcommand{\theHequation}{endmatter.\thesection.\arabic{equation}}
\setcounter{secnumdepth}{1}

\section{Spinon plasmons in the \texorpdfstring{$U(1)_\pi$}{U(1)\_pi} QSI phase}\label{app:sp_in_piQSI}
In the $U(1)_\pi$ QSI phase, interband transitions yield $\Im \chi^{(0)}_{\rm QQ} (\bm{q} \rightarrow 0, \Omega_{\rm sp}) \neq 0$, which gives rise to damping of the spinon plasmons. 
Even more importantly, the high-frequency expansion is not self-consistent, so that solving Eq.~\eqref{eq:coll_modes} requires the noninteracting response $\chi^{(0)}_{\rm QQ} (\bm{q}, \omega)$ at finite frequencies.
As in the $U(1)_0$ phase, the spinon-antispinon pair contribution $\chi^{(0), \rm{pair}}_{\rm QQ}$ has a negligible effect on the spinon plasmons, and it is not considered in the following (see Sec.~\ref{app:QQ_resp_func} of the Supplemental Material~\cite{SM}).

The high-frequency expansion still applies to the intraband contribution, yielding
\begin{align}
    \chi^{(0),\rm intra}_{\rm QQ}(\bm{q}, \omega) \approx \frac{1}{\hbar^2\omega^2} \sum_{\alpha,\beta} M^{\rm intra}_{\alpha\beta} \, q_\alpha q_\beta ~,\\
    M^{\rm intra}_{\alpha\beta} = -\frac{2}{N \vuc} \sum_{\bm{k}, \tau} n'_{\bm{k},\tau} \, \partial_\alpha \varepsilon_{\bm{k}, \tau} \, \partial_\beta \varepsilon_{\bm{k}, \tau} ~,
\end{align}
where $\tau \in \{\pm 1\}$ labels the two distinct spinon bands.
On the other hand, the interband contribution in the long-wavelength limit is given by
\begin{align}
    &\chi^{(0),\rm inter}_{\rm QQ}(\bm{q}, \omega) \approx \sum_{\alpha,\beta} K_{\alpha\beta}(\omega) \, q_\alpha q_\beta ~,\\
    &K_{\alpha\beta}(\omega) = \frac{1}{2 N \vuc} \sum_{\bm{k}, \tau_1 \neq \tau_2} \frac{n_{\bm{k},\tau_1} - n_{\bm{k},\tau_2}}{\hbar\omega + \varepsilon_{\bm{k},\tau_1} - \varepsilon_{\bm{k},\tau_2} + i\epsilon} \nonumber\\
    &\hspace{4.5em} \times \energysymsq{\bm{k}}{\tau_1}{\bm{k}}{\tau_2} g^{(\pi)}_{\alpha\beta}(\bm{k}) ~,
\end{align}
where $g^{(\pi)}_{\alpha\beta}(\bm{k})$ is the sublattice-coherence tensor defined in Sec.~\ref{app:QGT}.
Symmetry arguments analogous to those leading to Eq.~\eqref{eq:isotropic_QSL_plasma_frequency} show that $M^{\rm intra}_{\alpha\beta} = M^{\rm intra}_{xx} \delta_{\alpha \beta}$ and $K_{\alpha\beta}(\omega) = K_{xx}(\omega) \delta_{\alpha \beta}$.

\begin{figure}[t]
    \centering
    \includegraphics[width=\columnwidth]{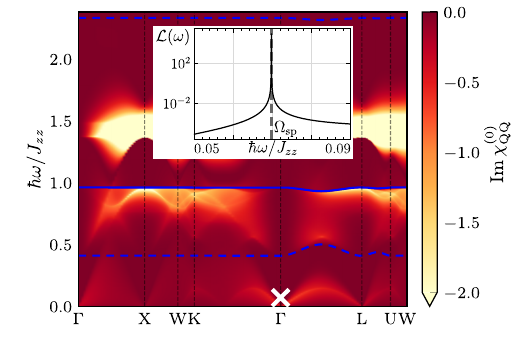}
    \caption{$\Im \chi^{(0)}_{\rm QQ}$ (in units of $(\vuc J_{zz})^{-1}$) in the $U(1)_\pi$ QSI phase ($J_{\pm}/J_{zz} = -0.33$ and $\beta J_{zz} = 12.5$) along a high-symmetry path in the BZ. The solid blue line marks the upper edge of the continuum of intraband and interband transitions of thermally excited spinons and antispinons, while the dashed blue lines bound the pair creation and annihilation continuum. The spinon plasmon frequency, represented by the white cross, lies well within this region. The inset shows the loss function, sharply peaked at the spinon plasmon frequency $\Omega_{\rm sp}$.}
    \label{fig:loss_func_piqsl}
\end{figure}

To visualize the spinon plasmons in the presence of damping, we consider the loss function
\begin{equation}
\mathcal{L} (\bm{q}, \omega) = -\frac{v_{\bm q} \Im\chi^{(0)}_{\rm QQ} }{(1 - v_{\bm q} \Re \chi^{(0)}_{\rm QQ})^2 + (v_{\bm q} \Im \chi^{(0)}_{\rm QQ})^2} ~.
\end{equation}
Since $\chi^{(0)}_{\rm QQ} \sim \mathcal{O} (q^2)$ in the long-wavelength limit, the loss function is independent of $|\bm{q}|$.
To evaluate $K_{xx}(\omega)$, we compute its imaginary part numerically using the linear tetrahedron method (see Sec.~\ref{app:LTM} of the Supplemental Material~\cite{SM}) and obtain the real part from the Kramers-Kronig relations.
Fig.~\ref{fig:loss_func_piqsl} shows $\Im \chi_{\rm QQ}^{(0)}$ and the loss function for a set of parameters.

We find that the real part of the noninteracting response is dominated by the intraband contribution.
Consequently, the resulting frequency of the spinon plasmons approximately follows Eq.~\eqref{eq:isotropic_QSL_plasma_frequency} (with the substitution $M_{xx} \rightarrow M^{\rm intra}_{xx}$). Analogously to $\chi^{(0), \rm{pair}}_{\rm QQ}$, $\Re K_{xx}$ makes a small contribution to the background dielectric function $\epsilon_{\rm b}$, while $\Im K_{xx}$ gives rise to weak damping.
The latter can be estimated by solving Eq.~\eqref{eq:coll_modes} for complex frequency $\Omega_{\rm sp} - i \gamma_{\rm sp}$, where $\gamma_{\rm sp}>0$ is the decay rate, perturbatively in $\gamma_{\rm sp} \ll \Omega_{\rm sp}$. This yields
\begin{equation}
\gamma_{\rm sp} \approx \frac{\Im \chi^{(0)}_{\rm QQ} (\bm{q}, \Omega_{\rm sp})}{\left.\frac{\partial}{\partial \omega} \Re \chi^{(0)}_{\rm QQ} \right|_{\bm{q}, \Omega_{\rm sp}}}~,
\end{equation}
which gives $\gamma_{\rm sp}/\Omega_{\rm sp} \simeq 5 \times 10^{-6} $ for the parameters considered. 

\section{Spinon plasmons in the \texorpdfstring{$U(1)_0$}{U(1)\_0} CFM phase}
\begin{figure}[t]
    \centering
    \begin{overpic}[width=\columnwidth]{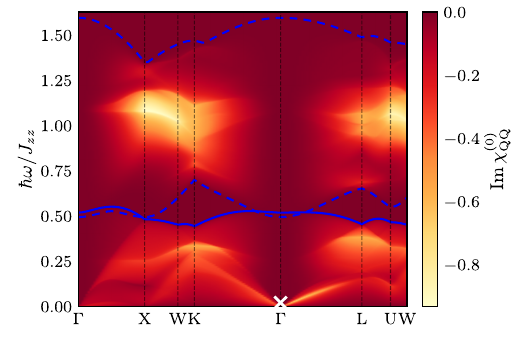}
        \put(10,68){(a)}
    \end{overpic}\\[-8pt]
    \begin{overpic}[width=\columnwidth]{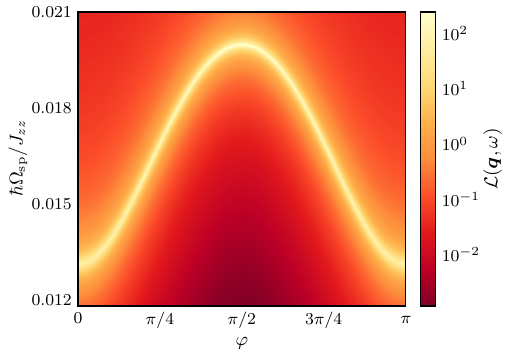}
        \put(10,71){(b)}
    \end{overpic}
    \caption{(a) $\Im \chi^{(0)}_{\rm QQ}$ (in units of $(\vuc J_{zz})^{-1}$) in the $U(1)_0$ CFM phase ($J_{\pm}/J_{zz} = 0.046$, $J_{z\pm}/J_{zz} = 0.07$ and $\beta J_{zz} = 10$) along a high-symmetry path in the BZ. The solid blue line marks the upper edge of the continuum of intraband and interband transitions of thermally excited spinons and antispinons, while the dashed blue lines bound the pair creation and annihilation continuum. The spinon plasmon frequency, represented by the white cross, lies well within this region.
    (b) Loss function evaluated in the long-wavelength limit, as a function of $\Omega_{\rm sp}$ and of the angle $\varphi$ between $\bm{q}$ and the $x$-axis. The highest values of the loss function identify the frequency of the spinon plasmon.}
    \label{fig:loss_func}
\end{figure}

In the $U(1)_0$ CFM phase, the global magnetization gives rise to a uniaxial matrix, $M_{\alpha \beta} = \mathrm{diag}(M_{xx}, M_{yy}, M_{yy})$.
As in the $U(1)_\pi$ QSI phase, interband transitions yield $\Im \chi^{(0)}_{\rm QQ} (\bm{q} \rightarrow 0, \Omega_{\rm sp}) \neq 0$ (see Sec.~\ref{app:QQ_resp_func} of the Supplemental Material~\cite{SM}), so that the spinon plasmons are damped.
Following the procedure of Sec.~\ref{app:sp_in_piQSI}, we obtain the same equations, but with the CFM spinon dispersions $\varepsilon_{\bm{k}, \eta}$ and sublattice-coherence tensor $g^{(0)}_{\alpha \beta} (\bm{k})$.
Fig.~\ref{fig:loss_func} shows the loss function for a combination of the couplings $J_{\pm}$ and $J_{z\pm}$.
Here, too, the real part of the noninteracting response is dominated by the intraband contribution.
Consequently, the resulting frequency of the spinon plasmons is approximately given by:
\begin{equation}\label{eq:coll_modes_CFM}
    \hbar \Omega_{\rm sp} = \sqrt{4 \pi e^2_{\rm eff} \left( M^{\rm intra}_{xx} \cos^2 \varphi + M^{\rm intra}_{yy} \sin^2 \varphi \right)} ~,
\end{equation}
where $\varphi$ is the angle between $\bm{q}$ and the $x$-axis.
The damping is estimated to be $\gamma_{\rm sp}/\Omega_{\rm sp} \lesssim 8 \times 10^{-3}$ for the parameters considered here. 
%
%

\section{\label{app:QGT} Quantum geometric tensor}
For a Hamiltonian that depends smoothly on a set of parameters $\bm{k}$, the variation of its eigenstates $\ket{u_{\bm{k}}}$ across the parameter space is captured by the \textit{quantum geometric tensor} (QGT)~\cite{gao2026}:
\begin{equation}
    \mathcal{Q}_{\alpha \beta}(\bm{k}) = \braket{\partial_\alpha u_{\bm{k}}}{\partial_\beta u_{\bm{k}}} - \braket{\partial_\alpha u_{\bm{k}}}{u_{\bm{k}}} \braket{u_{\bm{k}}}{\partial_\beta u_{\bm{k}}} ~.
\end{equation} 
To compute the QGT, we express the operators $\tilde{\Phi}_{\bm k}$ and $\tilde{\Pi}_{\bm k}$ that appear in the original Hamiltonian (see Supplemental Material~\cite{SM}, Sec.~\ref{app:GMFT_Hamiltonian}) in terms of the diagonalizing operators. 

In the $U(1)_\pi$ QSI phase, this procedure yields the following eigenvectors:
\begin{equation}
\scalebox{0.62}{$
    \setlength{\arraycolsep}{2pt}
    \begin{aligned}
    \ket{u^\eta_{\bm{k},+}} &= \frac{1}{\mathcal{N}_{\bm{k},+}}
    \begin{pmatrix}
    2 \sqrt{\frac{J_{zz}}{\varepsilon_{\bm{k},+}}} \cos\frac{\vartheta^\eta_{\bm{k}}}{2}, &
    2 \sqrt{\frac{J_{zz}}{\varepsilon_{\bm{k},+}}} e^{i \phi^\eta_{\bm{k}}} \sin\frac{\vartheta^\eta_{\bm{k}}}{2}, &
    -i \sqrt{\frac{\varepsilon_{\bm{k},+}}{J_{zz}}} \cos\frac{\vartheta^\eta_{\bm{k}}}{2}, &
    -i \sqrt{\frac{\varepsilon_{\bm{k},+}}{J_{zz}}} e^{i \phi^\eta_{\bm{k}}} \sin\frac{\vartheta^\eta_{\bm{k}}}{2}
    \end{pmatrix}^{\mathsf{T}}, \\
    \ket{u^\eta_{\bm{k},-}} &= \frac{1}{\mathcal{N}_{\bm{k},-}}
    \begin{pmatrix}
    -2 \sqrt{\frac{J_{zz}}{\varepsilon_{\bm{k},-}}} e^{-i \phi^\eta_{\bm{k}}} \sin\frac{\vartheta^\eta_{\bm{k}}}{2}, &
    2 \sqrt{\frac{J_{zz}}{\varepsilon_{\bm{k},-}}} \cos\frac{\vartheta^\eta_{\bm{k}}}{2}, &
    i \sqrt{\frac{\varepsilon_{\bm{k},-}}{J_{zz}}} e^{-i \phi^\eta_{\bm{k}}} \sin\frac{\vartheta^\eta_{\bm{k}}}{2}, &
    -i \sqrt{\frac{\varepsilon_{\bm{k},-}}{J_{zz}}} \cos\frac{\vartheta^\eta_{\bm{k}}}{2}
    \end{pmatrix}^{\mathsf{T}} ~,
    \end{aligned}
$}
\end{equation}
where $\mathcal{N}^2_{\bm{k},\tau} = \frac{4 J_{zz}}{\varepsilon_{\bm{k},\tau}} + \frac{\varepsilon_{\bm{k},\tau}}{J_{zz}}$ is a normalization factor ($\tau = \pm$), and the unit vector $\hat{\bm{n}}^{\eta}_{\bm{k}}$ with polar angles $\vartheta^\eta_{\bm{k}}$ and $\phi^\eta_{\bm{k}}$ is defined in Sec.~\ref{app:Ham_U(1)_pi} of the Supplemental Material~\cite{SM}.
The remaining four eigenvectors are obtained by reversing the signs of the last two components of $\ket{u^\eta_{\bm{k},\pm}}$.

Notably, these eigenvectors can be factorized into tensor products, separating the energy and sublattice degrees of freedom:
\begin{equation}
    \ket{u^\eta_{\bm{k},\tau}} = \frac{1}{\mathcal{N}_{\bm{k},\tau}}
    \begin{pmatrix} 2 \sqrt{\frac{J_{zz}}{\varepsilon_{\bm{k},\tau}}} \\[0.4em] -i \sqrt{\frac{\varepsilon_{\bm{k},\tau}}{J_{zz}}} \end{pmatrix}
    \otimes \ket{\chi^\eta_{\bm{k},\tau}} ~,
\end{equation}
where $\ket{\chi^\eta_{\bm{k},\pm}}$ are the eigenvectors of $\hat{\bm{n}}^\eta_{\bm k} \cdot \bm{\sigma}$ with eigenvalues $\pm 1$, and $\sigma$ is the vector of Pauli matrices.
Exploiting the additivity of the QGT for tensor product states, the QGT decomposes into two independent parts:
\begin{equation}
    \mathcal{Q}_{\alpha \beta} = \mathcal{Q}^{(\varepsilon,\tau)}_{\alpha\beta} + \mathcal{Q}^{(\pi,\eta,\tau)}_{\alpha\beta} ~,
\end{equation}
where the two contributions correspond to the QGT of the respective sub-states.
Performing some algebraic manipulations, the energy contribution simplifies to
\begin{equation}\label{eq:QGT_energy_contr_pi}
   \mathcal{Q}^{(\varepsilon,\tau)}_{\alpha\beta} = \frac{4J_{zz}^2}{(\varepsilon^2_{\bm{k},\tau} + 4J^2_{zz})^2} (\partial_\alpha \varepsilon_{\bm{k},\tau})(\partial_\beta \varepsilon_{\bm{k},\tau}) ~.
\end{equation}
Conversely, the sublattice contribution is given by
\begin{equation}
    \mathcal{Q}^{(\pi,\eta,\tau)}_{\alpha\beta} = \frac{1}{4} \left[ \partial_\alpha \hat{\bm{n}}^\eta_{\bm k} \cdot \partial_\beta \hat{\bm{n}}^\eta_{\bm k} + i \, \tau \, \hat{\bm{n}}^\eta_{\bm k} \cdot \left( \partial_\alpha \hat{\bm{n}}^\eta_{\bm k} \times \partial_\beta \hat{\bm{n}}^\eta_{\bm k} \right) \right] ~.
\end{equation}
The real part identifies the sublattice-coherence tensor $g^{(\pi)}_{\alpha \beta} = \frac{1}{4} \partial_\alpha \hat{\bm{n}}^\eta_{\bm k} \cdot \partial_\beta \hat{\bm{n}}^\eta_{\bm k}$, which is identical for $\eta = \mathrm{I}, \mathrm{II}$.

An analogous analysis applies to the CFM phase.
The energy contribution to the QGT takes the same form as in Eq.~\eqref{eq:QGT_energy_contr_pi}. 
Conversely, the phase contribution can be written as $\mathcal{Q}^{(0)} = g^{(0)} - \frac{i}{2} \Omega^{(0)}$, where we introduced the sublattice-coherence tensor
\begin{equation}
    g^{(0)}_{\alpha \beta} (\bm{k}) = \frac{1}{4} \partial_\alpha \phi_{\bm{k}} \, \partial_\beta \phi_{\bm k} ~,
\end{equation}
and the Berry curvature $\Omega^{(0)}$. Here, $\phi_{\bm k}$ is the phase such that $M_{\bm{k}}/|M_{\bm{k}}| = e^{i\phi_{\bm{k}}}$, where $M_{\bm k} = \sum_{\nu} \varepsilon_{\nu} e^{i \bm{k} \cdot \bm{e}_{\nu}}$ is a geometric factor.

The QGT is real and non-singular everywhere, except at $M_{\bm k} = 0$, i.e., for the nodal lines $\bm{k} \parallel \hat{y}$ or $\bm{k} \parallel \hat{z}$ (where the spinon bands touch). In the proximity of the nodal lines, the system can be described by an effective two-level Hamiltonian $H_{\rm eff} \propto \bm{d} (\bm{k}) \cdot \bm{\sigma}$, where $\bm{d}(\bm{k}) = \begin{pmatrix} \Re M_{\bm k}, \Im M_{\bm k}, m \end{pmatrix}$ and $m \rightarrow 0^+$ is a regularizing term that takes care of the degeneracy at the nodal line.
It follows that a singular Berry curvature $\Omega^{(0)}$ arises on the nodal lines~\cite{gao2026}.
%
%

\clearpage
\onecolumngrid
\begin{center}
\large\bfseries Supplemental Material for “Spinon plasmons in quantum spin ice”\par\smallskip
\normalfont\normalsize Marco Catapano~$^{1,2,3}$, Claudio Castelnovo$^{3}$, and Marco Polini$^{2}$

\vspace{0.1cm}
{\small
$^1$~Scuola Normale Superiore, Piazza dei Cavalieri 7, I-56126 Pisa,~Italy \\
$^2$~Dipartimento di Fisica dell'Universit\`a di Pisa, Largo Bruno Pontecorvo 3, I-56127 Pisa,~Italy \\
$^3$~TCM Group, Cavendish Laboratory, JJ Thomson Avenue, Cambridge CB3 0US, United Kingdom
}
\end{center}
\setcounter{secnumdepth}{2}
\makeatletter
\@removefromreset{equation}{section}
\makeatother
\setcounter{section}{0}
\setcounter{equation}{0}
\setcounter{figure}{0}
\suppressfloats[t]
\renewcommand{\thesection}{S\arabic{section}}
\renewcommand{\thesubsection}{\thesection.\Alph{subsection}}
\makeatletter\renewcommand{\p@subsection}{}\makeatother
\renewcommand{\theequation}{S\arabic{equation}}
\renewcommand{\thefigure}{S\arabic{figure}}
\renewcommand{\theHequation}{supp.\arabic{equation}}
\renewcommand{\theHfigure}{supp.\arabic{figure}}

\SMreferences

%
\section{Pyrochlore lattice}
\label{app:pyrochlore_lattice}
The pyrochlore lattice consists of a network of corner-sharing tetrahedra. It is tetrapartite, and each sublattice forms a face-centered cubic (FCC) lattice. 
The structure can be viewed as comprising two inequivalent tetrahedra, which we shall refer to as ``up'' and ``down''. Each vertex is shared by exactly one ``up'' and one ``down'' tetrahedron. The centers of these tetrahedra form a diamond lattice, which is the dual lattice to the pyrochlore lattice. Specifically, the centers of the ``up'' and ``down'' tetrahedra constitute two interpenetrating FCC sublattices, denoted by $\rm{I}$ and $\rm{II}$.

Following the convention of Ref.~\onlinecite{balents2011}, we set the origin of a global coordinate system at the center of an ``up'' tetrahedron. It is convenient to introduce a local coordinate system for each of the four sites $i \in \{0,1,2,3\}$ belonging to this central tetrahedron. The local $\bm{\hat{e}}_i$ axis (often referred to as the local $z$-axis) is defined as the unit vector pointing from the tetrahedron's center to the vertex $i$. The remaining two axes, $\bm{\hat{a}}_i$ and $\bm{\hat{b}}_i$, are chosen such that $(\bm{\hat{a}}_i, \bm{\hat{b}}_i, \bm{\hat{e}}_i)$ forms a right-handed orthonormal basis. Explicitly, the vectors $\bm{\hat{e}}_i$ and $\bm{\hat{a}}_i$ are given by:
\begin{align}
    &\bm{\hat{e}}_0 = (1, 1, 1)/\sqrt{3},\quad \bm{\hat{e}}_1 = (1, -1, -1)/\sqrt{3},\quad \bm{\hat{e}}_2 = (-1, 1, -1)/\sqrt{3},\quad \bm{\hat{e}}_3 = (-1, -1, 1)/\sqrt{3}, \nonumber\\
    &\bm{\hat{a}}_0 = (-2, 1, 1)/\sqrt{6},\quad \bm{\hat{a}}_1 = (-2, -1, -1)/\sqrt{6},\quad \bm{\hat{a}}_2 = (2, 1, -1)/\sqrt{6},\quad \bm{\hat{a}}_3 = (2, -1, 1)/\sqrt{6} ~,
\end{align}
and $\bm{\hat{b}}_i = \bm{\hat{e}}_i \times \bm{\hat{a}}_i$.

The four nearest-neighbour vectors connecting a site on sublattice $\rm{I}$ to its adjacent sites on sublattice $\rm{II}$ in the diamond lattice are given by $\bm{e}_{\mu} = \frac{a \sqrt{3}}{4} \bm{\hat{e}}_{\mu}$, where $\mu \in \{0,1,2,3\}$ and $a$ is the cubic lattice constant. Consequently, the four pyrochlore sites of the ``up'' tetrahedron at the origin are located at $\bm{e}_{\mu} / 2$. The primitive translation vectors of the FCC lattice can then be chosen as $\bm{A}_{i} = \bm{e}_0 - \bm{e}_{i}$ for $i \in \{1,2,3\}$. 

\begin{figure}[t]
    \centering
    \includegraphics[width=0.49\textwidth]{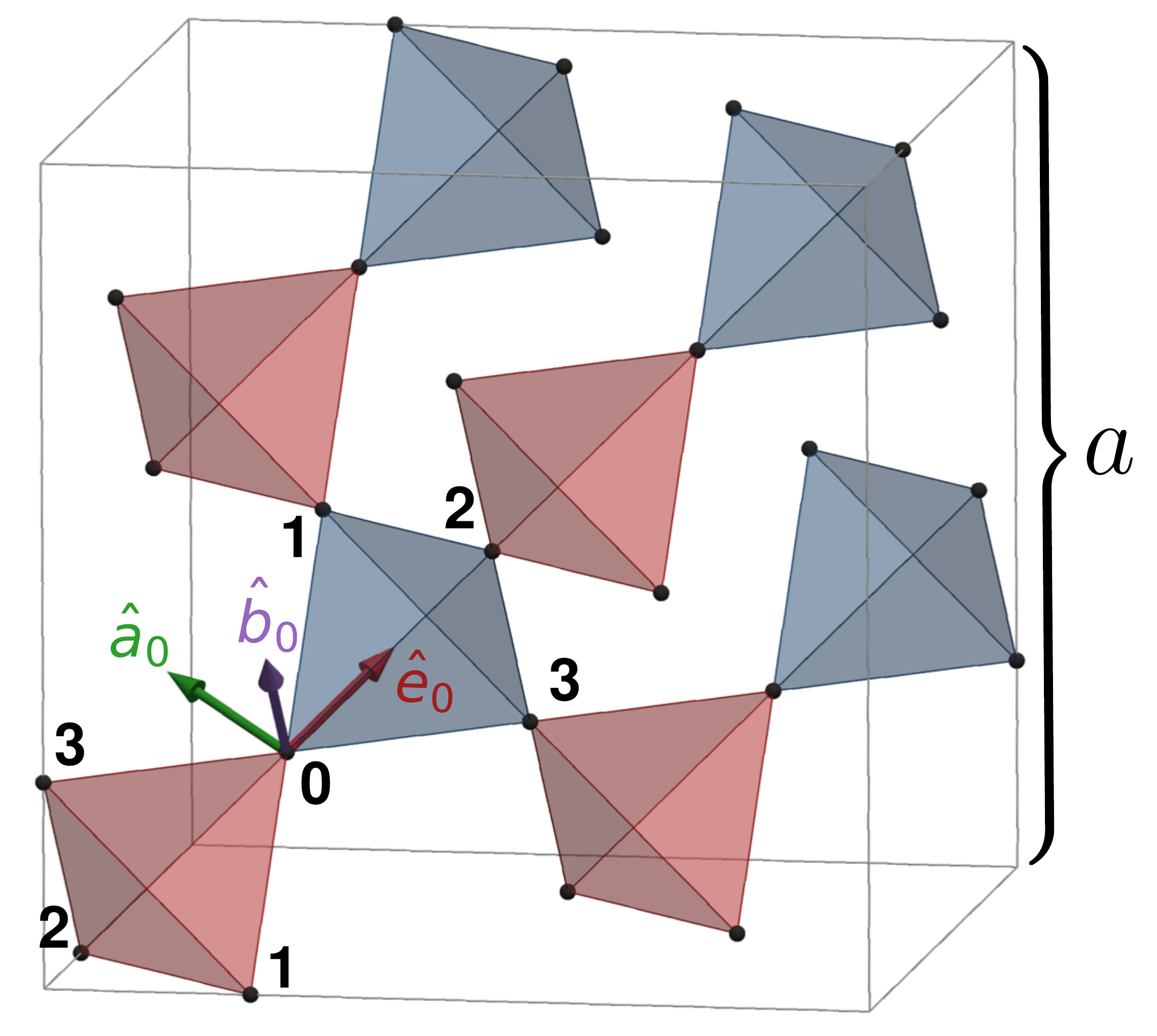}
    \caption{Cubic unit cell of the pyrochlore lattice consisting of four ``up'' (red)  and ``down'' (blue) tetrahedra. The cubic unit cell linear size $a$ is the reference lattice parameter we adopt in our notation. Vertex site indices ($0, 1, 2, 3$) and the local coordinate basis $(\bm{\hat{e}}_0, \bm{\hat{a}}_0, \bm{\hat{b}}_0)$ at site $0$ are shown.
    }
    \label{fig:coords_pyro}
\end{figure}

To analyze the system's momentum-space properties, we construct the reciprocal lattice. Because the underlying Bravais lattice is FCC, the reciprocal lattice is body-centered cubic (BCC). Its primitive vectors are defined by $\bm{B}_1 = 2 \pi \frac{\bm{A}_2 \times \bm{A}_3}{\vuc}$, along with cyclic permutations for $\bm{B}_2$ and $\bm{B}_3$. Here, $\vuc = a^3/4$ denotes the volume of the pyrochlore unit cell.
The first Brillouin zone (BZ) takes the shape of a truncated octahedron. Any wavevector $\bm{k}$ within the BZ can be expanded as:
\begin{equation}
    \bm{k} = \sum_{i} q_i \bm{B}_i ~,
\end{equation}
where $-1/2 < q_i < 1/2$, which allows us to work with a ``cubic'' BZ.
%
%

%
\section{GMFT Hamiltonian}
\label{app:GMFT_Hamiltonian}

The starting point of our analysis is the customary general nearest-neighbour exchange Hamiltonian on the pyrochlore lattice~\cite{udagawa2021}:
\begin{equation}
    H = \sum_{\langle ij\rangle} \Big\{ J_{zz} S_{i}^{z}S_{j}^{z} - J_{\pm} \left( S_{i}^{+} S_{j}^{-} + S_{i}^{-} S_{j}^{+} \right) + J_{\pm \pm} \left( \gamma_{i j} S_{i}^{+} S_{j}^{+} + \gamma^{*}_{i j} S_{i}^{-} S_{j}^{-} \right) - J_{z \pm} \left[S_{i}^{z} \left( \gamma^{*}_{i j} S_{j}^{+} + \gamma_{i j} S_{j}^{-} \right) + i \leftrightarrow j \right] \Big\} ~,
\end{equation}
where the complex matrix $\gamma$ is given by
\begin{equation}
    \gamma = 
    \begin{pmatrix}
        0 & 1 & w & w^2 \\
        1 & 0 & w^2 & w \\
        w & w^2 & 0 & 1 \\
        w^2 & w & 1 & 0
    \end{pmatrix} ~,
\end{equation}
and $w = e^{2 \pi i/ 3}$. In this paper, we focus on the case $J_{\pm \pm} = 0$. 

In order to massage this Hamiltonian into a form that we are able to use in our study, we follow the construction outlined in Ref.~\onlinecite{balents2011}. We introduce new degrees of freedom via an operator field $Q_{\bm r}$ with integer eigenvalues defined on the diamond lattice (formed by the centers of the tetrahedra of the pyrochlore lattice). Denoting the corresponding Hilbert space by $\mathcal{H}_Q$, the full Hilbert space is given by $\mathcal{H}_{\rm big} = \mathcal{H}_{\rm spin} \otimes \mathcal{H}_Q$, where $\mathcal{H}_{\rm spin}$ is the Hilbert space of the original Hamiltonian.
Next, we define the real, compact operator $\varphi_{\bm r}$ as the canonically conjugate operator to $Q_{\bm r}$, i.e. $[\varphi_{\bm r}, Q_{\bm{r}}] = i$.
It follows that in $\mathcal{H}_Q$ the operators $\Phi^{\dagger}_{\bm r} \equiv e^{i \varphi_{\bm r}}$ and $\Phi_{\bm r} = e^{-i \varphi_{\bm r}}$ act as raising and lowering operators, respectively, for $Q_{\bm r}$. Note that, by construction, $\Phi^{\dagger}_{\bm r} \Phi_{\bm r} = 1$.
To link this expanded system back to the original Hamiltonian, we restrict $\mathcal{H}_{\rm big}$ to the subspace $\mathcal{H}$ defined by the constraint
\begin{equation}
    Q_{\bm{r}} = \eta_{\bm{r}} \sum_{\mu} s^z_{\bm{r}, \bm{r} + \eta_{\bm{r}} \bm{e}_{\mu}} ~,
\end{equation}
where the vectors $\bm{e}_\mu$ connect the center of an "up" tetrahedron to its four adjacent centers, and the sign $\eta_{\bm{r}} = \pm 1$ indicates whether the site $\bm{r}$ belongs to sublattice $\mathrm{I}$ or $\mathrm{II}$ of the diamond lattice.
This constraint provides a clear physical interpretation for the operator $Q_{\bm{r}}$: it measures the spinon charge on the tetrahedron centered at $\bm{r}$, yielding a positive value when the majority of the spins point outward.
We now restrict the operators $Q_{\bm{r}}$, $\Phi_{\bm{r}}$, and $\Phi^\dagger_{\bm{r}}$ to the subspace $\mathcal{H}$ and define
\begin{equation}
    S^{\prime+}_{\bm{r}, \bm{r} + \bm{e}_\mu} = \Phi^\dagger_{\bm{r}} s^+_{\bm{r}, \bm{r} + \bm{e}_\mu} \Phi_{\bm{r} + \bm{e}_\mu} \,, \quad 
    S^{\prime z}_{\bm{r}, \bm{r} + \bm{e}_\mu} = s^z_{\bm{r}, \bm{r} + \bm{e}_\mu} ~,
\end{equation}
where $\bm{r} \in \mathrm{I}$, and $s^\pm_{\bm{r r'}}$, $s^z_{\bm{r r'}}$ act within the $\mathcal{H}_{\rm spin}$ subspace of $\mathcal{H}_{\rm big}$. 
It is straightforward to verify that the original matrix elements of the physical spin $\bm{S}$ are exactly reproduced by $\bm{S'}$, implying they are related by a unitary map $M:\mathcal{H}_{\rm spin} \to \mathcal{H}$. 
Under the unitary transformation $M$, the Hamiltonian becomes
\begin{align}
    H &= \frac{J_{zz}}{2} \sum_{\bm{r}\in \rm{I,II}}Q_{\bm{r}}^{2} - J_{\pm}\Bigg\{\sum_{\bm{r}\in \rm{I}}\sum_{\mu,\nu\ne\mu}\Phi_{\bm{r}+\bm{e}_{\mu}}^{\dagger}\Phi_{\bm{r}+\bm{e}_{\nu}}s_{\bm{r},\bm{r}+\bm{e}_{\mu}}^{-}s_{\bm{r},\bm{r}+\bm{e}_{\nu}}^{+} \nonumber\\
    &+ \sum_{\bm{r}\in \rm{II}}\sum_{\mu,\nu\ne\mu}\Phi_{\bm{r}-\bm{e}_{\mu}}^{\dagger}\Phi_{\bm{r}-\bm{e}_{\nu}}s_{\bm{r},\bm{r}-\bm{e}_{\mu}}^{+} s^{-}_{\bm{r},\bm{r}-\bm{e}_{\nu}}\Bigg\} \nonumber\\
    &- J_{z\pm}\Bigg\{\sum_{\bm{r}\in \rm{I}}\sum_{\mu,\nu\ne\mu}
    \gamma_{\mu\nu}^{*}\Phi_{\bm{r}}^{\dagger}\Phi_{\bm{r}+\bm{e}_{\nu}}s_{\bm{r},\bm{r}+\bm{e}_{\mu}}^{z}s_{\bm{r},\bm{r}+\bm{e}_{\nu}}^{+} \nonumber\\
    &+ \sum_{\bm{r}\in \rm{II}} \sum_{\mu,\nu\ne\mu} 
    \gamma_{\mu\nu}^{*}\Phi_{\bm{r}-\bm{e}_{\nu}}^{\dagger}\Phi_{\bm{r}} s_{\bm{r}-\bm{e}_{\mu}, \bm{r}}^{z} s_{\bm{r} -\bm{e}_{\nu},\bm{r}}^{+} + \mathrm{h.c.} 
    \Bigg\} ~.
\end{align}
Note that this Hamiltonian has a $U(1)$ lattice gauge symmetry, defined by
\begin{equation}
    \Phi_{\bm r} \rightarrow \Phi_{\bm r} e^{- i \chi_{\bm r}} ,\qquad s^{\pm}_{\bm{r}, \bm{r}'} \rightarrow s^{\pm}_{\bm{r}, \bm{r}'} e^{\pm i (\chi_{\bm r'} - \chi_{\bm r})} ~,
\end{equation}
where $\chi_{\bm r}$ denotes a real function defined on the diamond lattice.
Though this fact will not be used in the following, we mention it to clarify the terminology.

To treat this Hamiltonian, we employ GMFT. Retaining fluctuations only up to first order, we perform the approximation
\begin{equation}
    \Phi^{\dagger} \Phi s s \approx \, \Phi^{\dagger} \Phi \expval{s} \expval{s} + \expval{\Phi^{\dagger} \Phi} s \expval{s} + \expval{\Phi^{\dagger} \Phi} \expval{s} s - 2 \expval{\Phi^{\dagger} \Phi} \expval{s} \expval{s} ~,
\end{equation}
where the expectation values are evaluated with respect to the ground state of the system.
To proceed analytically, we introduce the following ansatz for the $U(1)_0$ phase ($J_{\pm} > 0$): 
\begin{equation}\label{eq:GMFT_ansatz}
    \expval{s^z_{\bm{r}, \bm{r} + \bm{e}_{\mu}}} = \frac{1}{2} \varepsilon_{\mu} \sin \theta \,, \quad
    \expval{s^{\pm}_{\bm{r}, \bm{r} + \bm{e}_{\mu}}} = \frac{1}{2} \cos \theta ~,
\end{equation}
where $\varepsilon = (1, 1, -1, -1)$. This ansatz is motivated by the 2-in, 2-out rule combined with ferromagnetic transverse interactions ($J_{\pm} > 0$), and is compatible with a magnetization along the global $x$-axis.

Performing the GMFT approximation, the Hamiltonian decouples as
\begin{equation}
    H \approx H^{\rm MF}_{\Phi} + H^{\rm MF}_{s} ~,
\end{equation}
where $H^{\rm MF}_{\Phi}$ is the spinon Hamiltonian containing the $\Phi^{\dagger} \Phi$ terms, and $H^{\rm MF}_{s}$ is the gauge Hamiltonian containing the spin operators $s$.
The latter takes the form
\begin{equation}
    H_{s}^{\rm MF} = -\sum_{\bm{r} \in \rm{I}} \sum_{\mu} \bm{h}_{\rm{eff},\mu} \cdot \bm{s}_{\bm{r},\bm{r}+\bm{e}_{\mu}} ~,
\end{equation}
where we introduced the effective field $\bm{h}_{\rm{eff},\mu}$, which depends on the Heisenberg couplings and on the GMFT parameters $\theta$ and $\lambda$ (see Ref.~\onlinecite{balents2011} for its explicit form).
This Hamiltonian describes a set of decoupled gauge spins $\bm{s}$ subjected to local effective fields $\bm{h}_{\rm{eff},\mu}$. In the mean-field ground state, each spin aligns with its respective effective field, thus self-consistently fixing the expectation values $\expval{\bm{s}_{\bm{r}, \bm{r} + \bm{e}_{\mu}}} = \frac{1}{2} \bm{h}_{\rm{eff}, \mu} / |\bm{h}_{\rm{eff}, \mu}|$.
This condition, combined with the constraint for $\langle \Phi^{\dagger}_{\bm r} \Phi_{\bm r} \rangle$ discussed below, determines the mean-field parameters $\theta$ and $\lambda$ as functions of the exchange couplings.
%
%

\subsection{Spinon Hamiltonian}
Our goal is to determine the spinon dispersion relation by diagonalizing the mean-field Hamiltonian $H^{\rm MF}_{\Phi}$. To this end, we must impose the constraint $\Phi^{\dagger}_{\bm r} \Phi_{\bm r} = 1$ at each site $\bm{r}$.
A rigorous treatment would involve introducing a site-dependent Lagrange multiplier $\lambda_{\bm r}$, which is analytically intractable. 
We therefore resort to a common approximation, relaxing the local constraint to a global one on the expectation value, $\langle \Phi^{\dagger}_{\bm r} \Phi_{\bm r} \rangle = \kappa$.
This is enforced by adding a single Lagrange multiplier term $\lambda \sum_{\bm{r}} \left( \Phi_{\bm{r}}^{\dagger} \Phi_{\bm{r}} - \kappa \right)$ to the Hamiltonian. As shown in Ref.~\onlinecite{desrochers2023}, once the local constraint is relaxed, there is no need to fix $\kappa = 1$. In fact, in the limit $J_{\pm} \rightarrow 0$ the correct spinon gap $\Delta = J_{zz}/2$ of CSI~\cite{castelnovo2011} is recovered if we choose $\kappa = 2$. For this reason, we adopt $\kappa = 2$ in our work, which amounts to scaling down the parameters $J_{\pm}/J_{zz}$ and $J_{z\pm}/J_{zz}$ in the phase diagram by a factor of $\kappa^2 = 4$.

To diagonalize $H^{\rm MF}_{\Phi}$, we define the operators $\Phi_{\bm{k}, \eta}$ in momentum space as
\begin{equation}
    \Phi_{\bm{k}, \eta} = \frac{1}{\sqrt{N}} \sum_{\bm{r} \in \eta} \Phi_{\bm r}
    e^{-i \bm{k} \cdot \bm{r}} ~,
\end{equation}
where $\eta \in \{\mathrm{I}, \mathrm{II}\}$ denotes the sublattice.
It follows that the spinon Hamiltonian can be conveniently written as
\begin{equation}\label{eq:H_MF_Phi_a}
    H^{\rm MF}_{\Phi} = H_{zz} + \sum_{\bm k} \Tilde{\Phi}^{\dagger}_{\bm k} G_{\bm k} \Tilde{\Phi}_{\bm{k}} ~,
\end{equation}
where we introduced: (i) the spinor notation 
$\tilde{A}_{\bm k}^{\dagger} = \begin{pmatrix}
        A_{\bm{k}, \rm{I}}^{\dagger} &
        A_{\bm{k}, \rm{II}}^{\dagger}    
    \end{pmatrix}$
for a generic momentum-space operator $A_{\bm{k}, \eta}$; (ii) the matrix
\begin{equation}
    G_{\bm k} =
    \begin{pmatrix}
        \lambda - \frac{1}{2} J_{\pm} \cos^2 \theta L_{\bm k} &
        - \frac{1}{2} J_{z \pm} \sin (2 \theta) M_{\bm k} \\
        - \frac{1}{2} J_{z \pm} \sin (2 \theta) M^*_{\bm k} &
        \lambda - \frac{1}{2} J_{\pm} \cos^2 \theta L_{\bm k}
    \end{pmatrix} \,;
\end{equation}
and (iii) the Hamiltonian 
\begin{equation}\label{eq:SM_Hzz}
    H_{zz} = \frac{J_{zz}}{2} \sum_{\bm{r}\in \rm{I,II}} Q_{\bm{r}}^{2} ~.
\end{equation}
We also introduced the geometric functions $L_{\bm k} = \sum_{\mu, \nu < \mu} \cos \left[ \bm{k} \cdot (\bm{e}_{\nu} - \bm{e}_{\mu}) \right]$ and $M_{\bm k} = \sum_{\nu} \varepsilon_{\nu} e^{i \bm{k} \cdot \bm{e}_{\nu}}$.

The diagonal form of the second term in Eq.~\eqref{eq:H_MF_Phi_a} is obtained by diagonalizing the matrix $G_{\bm{k}}$, which is achieved through the unitary matrix
\begin{equation}\label{eq:app_matU}
    U_{\bm k} = \frac{1}{\sqrt{2}}
    \begin{pmatrix}
        1 & 1 \\
        -\frac{M_{\bm k}^{*}}{|M_{\bm k}|} & \frac{M_{\bm k}^{*}}{|M_{\bm k}|}
    \end{pmatrix} ~.
\end{equation}
Therefore, introducing the spinor operator $\tilde{\Psi}_{\bm k} \equiv U_{\bm k}^{\dagger} \tilde{\Phi}_{\bm k}$, we obtain
\begin{equation}
    H^{\rm MF}_{\Phi} = H_{zz} + \sum_{\bm{k}, \eta} (\lambda - \ell_{\bm{k}, \eta})
    \Psi^{\dagger}_{\bm{k}, \eta} \Psi_{\bm{k}, \eta} ~,
\end{equation}
where $\ell_{\bm{k}, \rm{I}/\rm{II}} = \frac{1}{2} J_{\pm} \cos^2 \theta L_{\bm k} \mp \frac{1}{2} \left| J_{z \pm} \sin (2 \theta) M_{\bm k} \right|$.

We now turn to the $H_{zz}$ term. We consider all operators at a specific site $\bm{r}$, dropping the subscript for ease of notation. The key idea to decompose this term is that $Q$ is canonically conjugate to $\varphi$. Specifically, by momentarily relaxing the constraint $|\Phi| = 1$, we can interpret $\Phi = |\Phi| e^{-i \varphi}$ as a position operator in a two-dimensional space.
In this picture, $\varphi$ acts as the angular coordinate, implying that $Q$ corresponds to the angular momentum. 
More formally, we can introduce two Hermitian operators $x$ and $y$ such that
\begin{equation}
    \Phi = \frac{x + i y}{\sqrt{2}} ~.
\end{equation}
We further introduce $p_x$ and $p_y$ as the canonically conjugate momentum operators to $x$ and $y$, respectively (i.e., satisfying $[x, p_x] = [y, p_y] = i$ and $[x, p_y] = [y, p_x] = 0$), and define the momentum operator
\begin{equation}
    \Pi \equiv \frac{p_x + i p_y}{\sqrt{2}} ~.
\end{equation}
Notice that the following commutation relations hold:
\begin{equation}
    [\Phi, \Pi] = [\Phi^{\dagger}, \Pi^{\dagger}] = 0 \,, \quad 
    [\Phi, \Pi^{\dagger}] = [\Phi^{\dagger}, \Pi] = i ~.
\end{equation}
We can now represent $\Phi$ in polar coordinates as $\Phi = R e^{-i\varphi} / \sqrt{2}$ and fix $R = \sqrt{2} |\Phi| = \sqrt{2}$. It follows that
\begin{equation}
    \Pi^{\dagger} \Pi = \frac{1}{2} (p_x^2 + p_y^2) =- \frac{1}{2} \left[ \frac{1}{R} \pdv{}{R} \left( R \pdv{}{R} \right) + \frac{1}{R^2} \frac{\partial^2}{\partial \varphi^2} \right] \sim \frac{1}{4} Q^2 ~.
\end{equation}

Using this construction, the term $H_{zz}$ can be written in momentum space as
\begin{equation}
    H_{zz} = 2 J_{zz} \sum_{\bm k} \tilde{\Pi}^{\dagger}_{\bm k} \tilde{\Pi}_{\bm k} ~.
\end{equation}

To treat the two terms in $H^{\rm MF}_{\Phi}$ together, we introduce the spinor operator $\Tilde{\Pi}'_{\bm k} \equiv U^{\dagger}_{\bm k} \Tilde{\Pi}_{\bm k}$, so that $\Pi^{\prime \dagger}_{\bm{k}, \eta}$ is canonically conjugate to $\Psi_{\bm{k}, \eta}$.
Noting that $\tilde{\Pi}^{\prime \dagger}_{\bm k} \tilde{\Pi}'_{\bm k} = \tilde{\Pi}^{\dagger}_{\bm k} \tilde{\Pi}_{\bm k}$, we get 
\begin{equation}
    H^{\rm MF}_{\Phi} = \sum_{\bm{k}, \eta}
    \left[ 2 J_{zz} \Pi^{\prime \dagger}_{\bm{k}, \eta} \Pi'_{\bm{k}, \eta} +
    (\lambda - \ell_{\bm{k}, \eta}) \Psi^{\dagger}_{\bm{k}, \eta} \Psi_{\bm{k}, \eta}\right] ~.
\end{equation}
We can diagonalize this Hamiltonian by introducing two sets of operators $a_{\bm{k}, \eta}, b_{\bm{k}, \eta}$:
\begin{equation}
    a_{\bm{k}, \eta} = \frac{1}{2} \sqrt{\frac{\varepsilon_{\bm{k}, \eta}}{J_{zz}}} \Psi_{\bm{k}, \eta} + i \sqrt{\frac{J_{zz}}{\varepsilon_{\bm{k}, \eta}}} \Pi'_{\bm{k}, \eta}\,, \qquad b_{\bm{k}, \eta} = \frac{1}{2} \sqrt{\frac{\varepsilon_{\bm{k}, \eta}}{J_{zz}}} \Psi^{\dagger}_{-\bm{k}, \eta} + i \sqrt{\frac{J_{zz}}{\varepsilon_{\bm{k}, \eta}}} \Pi^{\prime \dagger}_{-\bm{k}, \eta} ~,
\end{equation} 
where we defined
\begin{equation}
    \varepsilon_{\bm{k}, \eta} = \sqrt{2 J_{zz}} \sqrt{\lambda - \ell_{\bm{k}, \eta}} ~.
\end{equation}
It is easy to verify that $[a_{\bm{k}, \eta}, a^{\dagger}_{\bm{k}, \eta}] = [b_{\bm{k}, \eta}, b^{\dagger}_{\bm{k}, \eta}] = 1$, while all other commutators vanish.
Consequently, the spinon Hamiltonian becomes
\begin{equation}
    H^{\rm MF}_{\Phi} = \sum_{\bm{k}, \eta} \sum_{t \in \{\pm 1\}}
    \varepsilon_{\bm{k}, \eta} \left[c^{\dagger}_{\bm{k}, \eta, t}  c_{\bm{k}, \eta, t} + \frac{1}{2} \right] ~,
\label{eq:H^MF_Phi}
\end{equation}
where we defined $c_{\bm{k}, \eta, +1} = a_{\bm{k}, \eta}$ and $c_{\bm{k}, \eta, -1} = b_{\bm{k}, \eta}$ for ease of notation.
This result demonstrates the existence of two distinct spinon bands with dispersion relations $\varepsilon_{\bm{k}, \eta}$, each possessing a twofold degeneracy associated with the index $t \in \{\pm 1\}$.

To clarify the physical meaning of this degeneracy, we evaluate the total charge carried by the single-particle excitations $\ket{\bm{k}, \eta, \pm 1} \equiv c^{\dagger}_{\bm{k}, \eta, \pm 1} \ket{0}$, where $\ket{0}$ denotes the ground state of $H^{\rm MF}_{\Phi}$.
From the angular momentum analogy, we can write the charge operator at any site $\bm{r}$ as $Q_{\bm{r}} = i (\Phi^\dagger_{\bm r} \Pi_{\bm r} - \Phi_{\bm r} \Pi^\dagger_{\bm r})$. Fourier transforming this and writing the result in terms of $a_{\bm{k}, \eta}$ and $b_{\bm{k}, \eta}$ yields
\begin{equation}\label{eq:SM_Q_U1_0}
    Q_{\bm{q},\eta} = \frac{1}{2\sqrt{N}} \sum_{\bm{k}} \sum_{\eta_1\eta_2} [U^\dagger_{\bm k}]_{\eta_1\eta}\, [U_{\bm{k}+\bm{q}}]_{\eta\eta_2} \Big[ C^+ \left( a^\dagger_{\bm{k},\eta_1} a_{\bm{k}+\bm{q},\eta_2} - b^\dagger_{-\bm{k}-\bm{q},\eta_2} b_{-\bm{k},\eta_1} \right) + C^- \left( a^\dagger_{\bm{k},\eta_1} b^\dagger_{-\bm{k}-\bm{q},\eta_2} - b_{-\bm{k},\eta_1} a_{\bm{k}+\bm{q},\eta_2} \right) \Big] ~,
\end{equation}
where we defined
\begin{equation}
    C^\pm_{\eta_1\eta_2}(\bm{k}, \bm{k}') \equiv \sqrt{\frac{\varepsilon_{\bm{k},\eta_1}}{\varepsilon_{\bm{k}',\eta_2}}} \pm \sqrt{\frac{\varepsilon_{\bm{k}',\eta_2}}{\varepsilon_{\bm{k},\eta_1}}} ~,
\end{equation}
and omitted for ease of notation the dependence of $C^{\pm}$ on the wavevectors and the band indices.
It follows that the total charge operator is given by
\begin{equation}
    \sum_{\bm{r} \in \mathrm{I,II}} Q_{\bm r} = \sqrt{N} \sum_\eta Q_{\bm{0},\eta} = \sum_{\bm{k},\eta} \left( a^\dagger_{\bm{k},\eta} a_{\bm{k},\eta} - b^\dagger_{\bm{k},\eta} b_{\bm{k},\eta} \right) ~,
\end{equation}
therefore unveiling the meaning of the index $t=\pm 1$ as the spinon charge of the excitation.

\begin{figure}[t]
    \centering
    \includegraphics[width=0.49\textwidth]{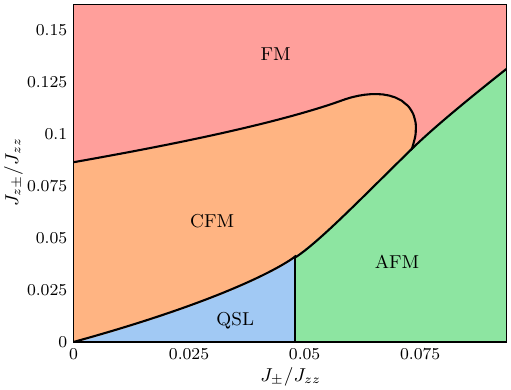}
    \caption{Phase diagram of the $U(1)_0$ phase in the GMFT approximation, including the slight correction to the AFM--FM transition line relative to Ref.~\onlinecite{balents2011} (see Ref.~\onlinecite{balents2013}). Note that the energies are scaled down by a factor of $\kappa^2 = 4$ with respect to Ref.~\onlinecite{balents2011}, owing to the different constraint $\langle \Phi^{\dagger}_{\bm r} \Phi_{\bm r} \rangle = \kappa$.}
    \label{fig:GMFT_phase_diagram}
\end{figure}

\begin{figure}[t]
    \centering
    \includegraphics[width=0.49\textwidth]{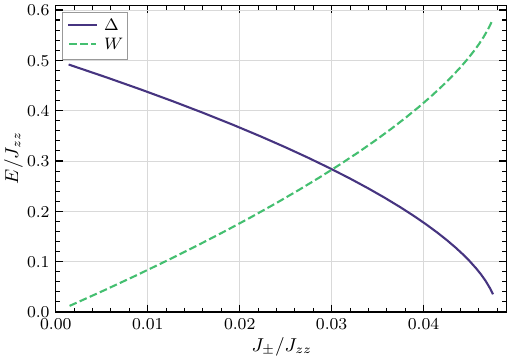}
    \caption{Gap ($\Delta$) and bandwidth ($W$) of the spinon dispersion in the $U(1)_0$ QSL phase, as a function of $J_{\pm}$.}
    \label{fig:GMFT_gap_bandwidth}
\end{figure}

The full phase diagram is reported in Fig.~\ref{fig:GMFT_phase_diagram} and shows the four phases discussed in the main text. Fig.~\ref{fig:GMFT_gap_bandwidth} shows the band gap $\Delta$ and the bandwidth $W$ as a function of $J_{\pm}$ in the QSL phase.

\subsection{\texorpdfstring{$U(1)_\pi$}{U(1)\_pi} QSI}\label{app:Ham_U(1)_pi}
In this section, we focus on the case $J_{z\pm} = 0$. In the $U(1)_{\pi}$ QSI, a $\pi$ flux threads every hexagonal plaquette, 
doubling the unit cell.
Following Ref.~\onlinecite{lee2012}, we choose the following ansatz:
\begin{equation}\label{eq:ansatz}
    \expval{s^z_{\bm{r}, \bm{r}+\bm{e}_\mu}} = 0 \,, \qquad
    \expval{s^\pm_{\bm{r}, \bm{r}+\bm{e}_\mu}} = \frac{1}{2} \, e^{\pm i \bar{A}_{\bm{r}, \bm{r}+\bm{e}_\mu}} \,, \qquad \bm{r} \in \mathrm{I} ~,
\end{equation}
where the phase $\bar{A}_{\bm{r}, \bm{r}'}$ is a static background gauge field felt by the spinons, giving rise to the $\pi$ flux. 
We fix the gauge by considering $\bar{A}_{\bm{r}, \bm{r}+\bm{e}_\mu} = \xi_\mu \, \bm{Q} \cdot \bm{r}$, where $\xi = (0,1,1,0)$ and $\bm{Q} = \frac{2\pi}{a}(1,0,0)$ is the X point of the BZ. The spinon Hamiltonian becomes
\begin{equation}
    H^{\rm MF}_{\Phi} = H_{zz} - \frac{J_\pm}{4} \sum_{\bm{r} \in \mathrm{I}} \sum_{\mu, \nu \neq \mu} \zeta_{\bm r}^{\xi_\mu + \xi_\nu} \Big[ \Phi^\dagger_{\bm{r}+\bm{e}_\mu} \Phi_{\bm{r}+\bm{e}_\nu}
    + (-1)^{\delta_{\mu 2} + \delta_{\nu 2}} \, \Phi^\dagger_{\bm{r}+\bm{A}_\mu} \Phi_{\bm{r}+\bm{A}_\nu} \Big] +
    \lambda \sum_{\bm{r} \in \mathrm{I,II}} \left( \Phi^\dagger_{\bm r} \Phi_{\bm r} - 2 \right) ~,
\end{equation}
where $H_{zz}$ is given in Eq.~\eqref{eq:SM_Hzz}, $\zeta_{\bm r} \equiv e^{i \bm{Q} \cdot \bm{r}} = (-1)^{n_2 + n_3}$ for $\bm{r} = n_1 \bm{A}_1 + n_2 \bm{A}_2 + n_3 \bm{A}_3 \in \mathrm{I}$, and for ease of notation we consider $\bm{A}_0 = 0$.
Note how the gauge fixing has broken the translation symmetries by $\bm{A}_2$ and $\bm{A}_3$ of the original FCC lattice.
The new enlarged magnetic unit cell contains 4 sites and is delimited by $\bm{A}_1$, $\bm{A}_2 - \bm{A}_3$ and $\bm{A}_2 + \bm{A}_3$.
We label the four inequivalent sublattices as:
\begin{equation}
    \mathrm{I}_1 = \{ \bm{r} \in \mathrm{I} : \zeta_{\bm r} = +1 \} \,, \qquad
    \mathrm{I}_2 = \{ \bm{r} \in \mathrm{I} : \zeta_{\bm r} = -1 \} = \mathrm{I}_1 + \bm{A}_2 \,, \qquad
    \mathrm{II}_m = \mathrm{I}_m + \bm{e}_0 \,,
\end{equation}
with $m \in \{1,2\}$. Each of them contains $N/2$ sites. The reduced Brillouin zone (RBZ) contains the vector $\bm{Q} = (\bm{B}_2 + \bm{B}_3)/2$, halving its volume with respect to the BZ as expected.

To diagonalize the Hamiltonian, we proceed in the same way as for the $U(1)_0$ phase, introducing the operator
\begin{equation}
    \Phi_{\bm{k}, \eta, m} = \sqrt{\frac{2}{N}} \sum_{\bm{r} \in \eta_m} \Phi_{\bm r} \, e^{-i \bm{k} \cdot \bm{r}} ~,
\end{equation}
where $\bm{k} \in \RBZ$. Substituting in the Hamiltonian and using the notation $\tilde{A}^\dagger_{\bm{k}, \eta} = \begin{pmatrix} A^\dagger_{\bm{k}, \eta, 1} & A^\dagger_{\bm{k}, \eta, 2} \end{pmatrix} $, we find
\begin{equation}
    H^{\rm MF}_{\Phi} = H_{zz} + \sum_{\bm{k} \in \RBZ} \sum_{\eta} \tilde{\Phi}^\dagger_{\bm{k}, \eta} \, G^\eta_{\bm k} \, \tilde{\Phi}_{\bm{k}, \eta} ~,
\end{equation}
Here, we defined the matrices
\begin{equation}
    G^\eta_{\bm k} = \lambda \mathds{1} - J_\pm \, \bm{h}^\eta_{\bm k} \cdot \bm{\sigma} ~,
\end{equation}
with $\bm{h}^{\rm I}_{\bm k} = \left( -s_x s_y, \; c_x s_z, \; c_y c_z \right)$, $\bm{h}^{\rm II}_{\bm k} = \left( c_x c_y, \; s_x c_z, \; -s_y s_z \right)$, $c_\alpha = \cos\left(\frac{k_\alpha a}{2}\right)$, and $s_\alpha = \sin\left(\frac{k_\alpha a}{2}\right)$ for $\alpha \in \{x,y,z\}$.
These matrices are diagonalized by the unitary transformations
\begin{equation}
    U^\eta_{\bm k} = \begin{pmatrix}
        \cos\frac{\vartheta^\eta_{\bm k}}{2} & -e^{-i\phi^\eta_{\bm k}} \sin\frac{\vartheta^\eta_{\bm k}}{2} \\
        e^{i\phi^\eta_{\bm k}} \sin\frac{\vartheta^\eta_{\bm k}}{2} & \cos\frac{\vartheta^\eta_{\bm k}}{2}
    \end{pmatrix} ~,
\end{equation}
where 
\begin{equation}
    \hat{\bm{n}}^\eta_{\bm k} = \bm{h}^\eta_{\bm k}/D_{\bm k} \equiv \left( \sin\vartheta^\eta_{\bm k} \cos\phi^\eta_{\bm k}, \; \sin\vartheta^\eta_{\bm k} \sin\phi^\eta_{\bm k}, \; \cos\vartheta^\eta_{\bm k} \right) ~,
\end{equation}
and
\begin{equation}
    D_{\bm k}^2 \equiv |\bm{h}^{\rm I}_{\bm k}|^2 = |\bm{h}^{\rm II}_{\bm k}|^2
    = \frac{1}{4} \Big[ 3 + \cos(k_x a)\cos(k_y a) + \cos(k_y a)\cos(k_z a) - \cos(k_z a)\cos(k_x a) \Big] ~.
\end{equation}

In the same fashion as in the $U(1)_0$ phase, we introduce the spinors $\tilde{\Psi}_{\bm{k},\eta} \equiv U^{\eta\dagger}_{\bm k} \tilde{\Phi}_{\bm{k},\eta}$ and $\tilde{\Pi}'_{\bm{k},\eta} \equiv U^{\eta\dagger}_{\bm k} \tilde{\Pi}_{\bm{k},\eta}$ and perform the canonical transformation
\begin{equation}
    a_{\bm{k},\eta,\tau} = \frac{1}{2}\sqrt{\frac{\varepsilon_{\bm{k},\tau}}{J_{zz}}} \, \Psi_{\bm{k},\eta,\tau} + i \sqrt{\frac{J_{zz}}{\varepsilon_{\bm{k},\tau}}} \, \Pi'_{\bm{k},\eta,\tau} \,, \qquad
    b_{\bm{k},\eta,\tau} = \frac{1}{2}\sqrt{\frac{\varepsilon_{\bm{k},\tau}}{J_{zz}}} \, \Psi^\dagger_{-\bm{k},\eta,\tau} + i \sqrt{\frac{J_{zz}}{\varepsilon_{\bm{k},\tau}}} \, \Pi'^\dagger_{-\bm{k},\eta,\tau} ~,
\end{equation}
where we defined
\begin{equation}
    \varepsilon_{\bm{k},\pm} = \sqrt{2 J_{zz} \left( \lambda \pm |J_\pm| D_{\bm k} \right)} ~.
\end{equation}
The Hamiltonian finally takes the form:
\begin{equation}
    H^{\rm MF}_{\Phi} = \sum_{\bm{k} \in \RBZ} \sum_{\eta, \tau} \sum_{t \in \{ \pm 1 \}} \varepsilon_{\bm{k},\tau} \left[ c^\dagger_{\bm{k},\eta,\tau,t} c_{\bm{k},\eta,\tau,t} + \frac{1}{2} \right] ~,
\end{equation}
with $c_{\bm{k},\eta,\tau,+1} = a_{\bm{k},\eta,\tau}$ and $c_{\bm{k},\eta,\tau,-1} = b_{\bm{k},\eta,\tau}$.
This shows that in the $U(1)_\pi$ phase there are two distinct bands $\varepsilon_{\bm{k}, \tau}$ labelled by the magnetic sublattice index $\tau$, each of which with degeneracy 4 given by the diamond sublattice index $\eta$ and the charge $t$. 
It is easy to check that the QSI phase extends up to $J_{\pm}/J_{zz} \simeq -1$~\cite{lee2012}.
%
%

\section{Charge-charge response function}\label{app:QQ_resp_func}
Given a system with a diagonalized Hamiltonian $H_0 = \sum_\alpha \varepsilon_\alpha\, c^\dagger_\alpha c_\alpha$ and two operators
\begin{equation}
    A = \sum_{\alpha\beta} \left[ A_{\alpha\beta}\, c^\dagger_\alpha c_\beta + \frac{1}{2} A^{(+)}_{\alpha\beta}\, c^\dagger_\alpha c^\dagger_\beta + \frac{1}{2} A^{(-)}_{\alpha\beta}\, c_\alpha c_\beta \right] ~,
\end{equation}
and similarly for B, we can compute the response function $\chi_{AB} (\omega)$ directly from its definition~\cite{giuliani2005}:
\begin{equation}
    \chi_{AB}(\omega) = -\frac{i}{\hbar} \int_0^\infty \mathrm{d}\tau\, \langle [A(\tau), B] \rangle_0\, e^{i(\omega + i\epsilon)\tau} ~.
\end{equation}
Here, $\expval{\cdot}_0$ is the average over the thermal state, $\epsilon \rightarrow 0^+$ is implicit and $A(\tau)$ is the time evolution of the operator $A$, which follows from $c_\alpha(\tau) = e^{-i\varepsilon_\alpha\tau/\hbar}\, c_\alpha$.
If the $c$-operators are bosonic, the thermal averages yield:
\begin{equation}\label{eq:chi_AB_full_single_particle}
    \chi_{AB}(\omega) = \sum_{\alpha\beta} \frac{n_\alpha - n_\beta}{\hbar\omega + \varepsilon_\alpha - \varepsilon_\beta + i\epsilon}\, A_{\alpha\beta} B_{\beta\alpha}
    + \frac{1}{2} \sum_{\alpha\beta} (1 + n_\alpha + n_\beta) \left[ \frac{A^{(-)}_{\alpha\beta} B^{(+)}_{\beta\alpha}}{\hbar\omega - \varepsilon_\alpha - \varepsilon_\beta + i\epsilon} - \frac{A^{(+)}_{\alpha\beta} B^{(-)}_{\beta\alpha}}{\hbar\omega + \varepsilon_\alpha + \varepsilon_\beta + i\epsilon} \right] ~.
\end{equation}
Note that $A_{\alpha\beta} = \langle \alpha | A | \beta \rangle$, $A^{(+)}_{\alpha\beta} = \langle \alpha\beta | A | 0 \rangle$, $A^{(-)}_{\alpha\beta} = \langle 0 | A | \alpha\beta \rangle$, and similarly for B.
The first term takes into account scattering between two single-particle states, while the second term takes into account creation and annihilation of pairs of particle.

\subsection{\texorpdfstring{$U(1)_0$}{U(1)\_0} phase}
Since the spinon Hamiltonian $H^{\rm MF}_{\Phi}$ has been cast in diagonal form in Eq.~\eqref{eq:H^MF_Phi}, we can evaluate the noninteracting GMFT response function. In order to do so, we first perform a Fourier transform:
\begin{equation}
    \chi^{(0)}_{\rm QQ} (\bm{r} \in \eta, \bm{r'} \in \eta', \omega) \equiv \chi^{(0)}_{Q_{\bm r} Q_{\bm r'}} (\omega) =
    \frac{\vuc}{N} \sum_{\bm{q}, \bm{q'}}  \chi^{(0)}_{\eta \eta'}(\bm{q}, \bm{q'}, \omega)e^{i \bm{q} \cdot \bm{r}} e^{i \bm{q'} \cdot\bm{r'}}~,
\end{equation}
where we introduced the sublattice-resolved momentum-space response function
\begin{equation}\label{eq:cpahrpd93}
\chi^{(0)}_{\eta \eta'}(\bm{q}, \bm{q'}, \omega) \equiv \frac{1}{\vuc} \chi_{Q_{\bm{q},\eta} Q_{\bm{q}',\eta'}}(\omega)
\end{equation}
Translational invariance leads to momentum conservation, i.e. $\chi^{(0)}_{\eta\eta'}(\bm{q},\bm{q}',\omega) = \chi^{(0)}_{\eta\eta'}(\bm{q},\omega)\, \delta_{\bm{q}',-\bm{q}}$.
The latter response is evaluated by making use of Eq.~\eqref{eq:chi_AB_full_single_particle} and of the matrix elements of the charge operator obtained from Eq.~\eqref{eq:SM_Q_U1_0}.
We thus find Eq.~\eqref{eq:total_chi_QQ}, where we defined the matrix
\begin{equation}
    D_{\eta_1 \eta_2}^{\bm{k}, \bm{k} + \bm{q}} = \left[1 + \cos (\phi_{\bm k} - \phi_{\bm{k} + \bm{q}}) \right] \delta_{\eta_1 \eta_2} + \left[ 1 - \cos (\phi_{\bm k} - \phi_{\bm{k} + \bm{q}}) \right] \left(1 - \delta_{\eta_1 \eta_2} \right) ~,
\end{equation}
and the phase $\phi_{\bm k}$ such that $M_{\bm{k}}/|M_{\bm{k}}| = e^{i\phi_{\bm{k}}}$. The pair contribution is given by:
\begin{equation}
    \chi^{(0), \rm{pair}}_{QQ}(\bm{q},\omega) = \frac{1}{4NV_{\rm u.c.}} \sum_{\bm{k},\eta_1,\eta_2} (1 + n_{\bm{k},\eta_1} + n_{\bm{k}+\bm{q},\eta_2})\, 
    \left( \frac{\varepsilon_{\bm{k},\eta_1}}{\varepsilon_{\bm{k}+\bm{q},\eta_2}} + \frac{\varepsilon_{\bm{k}+\bm{q},\eta_2}}{\varepsilon_{\bm{k},\eta_1}} - 2 \right)\, \frac{\varepsilon_{\bm{k},\eta_1} + \varepsilon_{\bm{k}+\bm{q},\eta_2}}{(\hbar\omega + i\epsilon)^2 - (\varepsilon_{\bm{k},\eta_1} + \varepsilon_{\bm{k}+\bm{q},\eta_2})^2}\, D^{\bm{k},\bm{k}+\bm{q}}_{\eta_1\eta_2} ~.
\end{equation}

Note that in the QSL phase the two spinon bands are degenerate, notably simplifying the response function through the relation $\sum_{\eta_1\eta_2} D^{\bm{k},\bm{k}+\bm{q}}_{\eta_1\eta_2} = 4$.
The pair contribution in the QSL phase can be expanded in the long-wavelength limit, yielding:
\begin{equation}
    \chi^{\rm pair}_{QQ}(\bm{q},\omega) \simeq - \sum_{\alpha, \beta}q_\alpha q_\beta P_{\alpha \beta} (\omega) + \mathcal{O}(q^4) \,, \quad
    P_{\alpha \beta} (\omega) = \frac{2}{NV_{\rm u.c.}} \sum_{\bm k} (1 + 2n_{\bm k})\, \frac{\partial_\alpha \varepsilon_{\bm k}\, \partial_\beta \varepsilon_{\bm k}}{\varepsilon_{\bm k} \left[ 4\varepsilon^2_{\bm k} - (\hbar\omega + i\epsilon)^2 \right]} ~.
\end{equation}
Symmetries of the pyrochlore lattice constrain the matrix $P$ to be a multiple of the identity, $P_{\alpha \beta}(\omega) = P_{xx}(\omega) \delta_{\alpha \beta}$.
It is sraightforward to see that $\Im \chi^{(0), \rm{pair}}_{QQ}(\bm{q},\omega) = 0$ for $\hbar \omega < 2 \Delta$, where $\Delta$ is the spinon gap. 
Therefore, defining the effective background dielectric function $\epsilon_{\rm b} (\omega) = 1 + 4 \pi e_{\rm eff}^2 P_{xx} (\omega)$, the spinon dispersion is renormalized as:
\begin{equation}\label{eq:app_Omega_sp_renorm}
    \hbar \Omega_{\rm sp} = \sqrt{\frac{4 \pi e^2_{\rm eff} M_{xx}}{\epsilon_{\rm b}(\Omega_{\rm sp})}} ~.
\end{equation}
For the frequencies $\Omega_{\rm sp}$ in the $U(1)_0$ phase, we find $\epsilon_{\rm b}(\Omega_{\rm sp}) - 1 \lesssim 10^{-2}$, thus having a negligible impact on the results.

\subsection{\texorpdfstring{$U(1)_\pi$}{U(1)\_pi} phase}
Similarly, in the $U(1)_\pi$ QSI phase we find:
\begin{equation}
    \chi^{(0)}_{\rm QQ}(\bm{q}, \omega) \approx q^2 \left[ \frac{M^{\rm intra}_{xx}}{\hbar^2\omega^2} + K_{xx}(\omega) - P_{xx}(\omega) \right] ~,
\end{equation}
where we identify the interband transitions contribution (which is absent in the $U(1)_0$ QSL phase)
\begin{equation}
    K_{\alpha\beta}(\omega) = \frac{1}{N \vuc} \sum_{\bm{k}} \frac{(n_{\bm{k},-} - n_{\bm{k},+}) (\varepsilon_{\bm{k},+} - \varepsilon_{\bm{k},-})}{(\hbar\omega + i\epsilon)^2 - (\varepsilon_{\bm{k},+} - \varepsilon_{\bm{k},-})^2} \energysymsq{\bm{k}}{+}{\bm{k}}{-} g^{(\pi)}_{\alpha\beta}(\bm{k}) ~,
\end{equation}
and the pair contribution
\begin{equation}
    P_{\alpha\beta}(\omega) = \frac{1}{N \vuc} \sum_{\bm{k}} \Bigg[ \sum_{\tau} \frac{(1 + 2n_{\bm{k},\tau}) \, \partial_\alpha \varepsilon_{\bm{k},\tau} \, \partial_\beta \varepsilon_{\bm{k},\tau}}{\varepsilon_{\bm{k},\tau} \left[ 4\varepsilon^2_{\bm{k},\tau} - (\hbar\omega + i\epsilon)^2 \right]}
    + \frac{(1 + n_{\bm{k},+} + n_{\bm{k},-}) \, (\varepsilon_{\bm{k},+} + \varepsilon_{\bm{k},-})}{(\varepsilon_{\bm{k},+} + \varepsilon_{\bm{k},-})^2 - (\hbar\omega + i\epsilon)^2} \left( \frac{\varepsilon_{\bm{k}, +}}{\varepsilon_{\bm{k}, -}} + \frac{\varepsilon_{\bm{k}, -}}{\varepsilon_{\bm{k}, +}} - 2\right) g^{(\pi)}_{\alpha\beta}(\bm{k}) \Bigg]~.
\end{equation}
In this case, the effective background dielectric function is $\epsilon_{\rm b} (\omega) = 1 + 4 \pi e_{\rm eff}^2 [P_{xx} (\omega) - K_{xx}(\omega)]$, which attains values as high as $\epsilon_{\rm b} \simeq 1.14$ for $J_{\pm}/J_{zz}=-0.33$.

\subsection{External damping}\label{app:response_function_damping}

In the presence of any kind of external damping $\Gamma$, a Boltzmann transport formalism can be adopted to derive Mermin's formula~\cite{giuliani2005}, which gives the response function $\chi_{\rm QQ}^{\rm imp}(\bm{q}, \omega)$ of the system in the presence of damping, in terms of the one in the clean limit, i.e.~$\chi^{(0)}_{\rm QQ}(\bm{q}, \omega)$:
\begin{equation}
    \chi^{\rm imp}_{\rm QQ}(\bm{q}, \omega) = \frac{\chi^{(0)}_{\rm QQ}(\bm{q}, \omega + i\Gamma)}{1 + \left( 1 - \dfrac{i\omega}{\Gamma} \right)^{-1} \left[ \dfrac{\chi^{(0)}_{\rm QQ}(\bm{q}, \omega + i\Gamma)}{\chi^{(0)}_{\rm QQ}(\bm{q}, 0)} - 1 \right]}~.
\end{equation}
Focusing on the $U(1)_0$ QSL phase, the high-frequency expansion of $\chi^{(0)}_{\rm QQ}$ yields
\begin{equation}
\chi^{\rm imp}_{\rm QQ}(\bm{q}, \omega) = \frac{M_{xx} q^2}{\hbar^2\, \omega\, (\omega + i\Gamma)} + \mathcal{O}\left((\hbar \omega)^{-4}\right)~.
\end{equation}
Using $\chi_{\rm QQ}^{\rm imp}$ to solve Eq.~\eqref{eq:coll_modes} and assuming $\Gamma \ll \Omega_{\rm sp}$, we find
\begin{equation}
\omega_{\rm sp}(\bm{q}) \simeq \Omega_{\rm sp} - i\frac{\Gamma}{2}~.    
\end{equation}
\section{Spinon plasmon dispersion}
\label{app:sp_corrections} 
Focusing on the $U(1)_0$ QSL phase, we can obtain the first correction to the spinon plasmons dispersion by expanding the response function. Owing to symmetry properties, the scattering contribution can be written as
\begin{equation}
    \chi^{(0), \rm{sc}}_{\rm QQ}(\bm{q}, \omega) = \frac{M^{(1)}(\bm{q})}{(\hbar \omega)^2} + \frac{M^{(3)}(\bm{q})}{(\hbar \omega)^4} + \mathcal{O}\left(\frac{1}{(\hbar\omega)^6}\right) ~.
\end{equation}
Owing to inversion symmetry, the odd powers of $\bm{q}$ vanish, so that we are left with
\begin{equation}
    M^{(1)}(\bm{q}) = M_{xx} q^2 + M_{\mu\nu\lambda\rho}^{(1,4)} q_\mu q_\nu q_\lambda q_\rho + \mathcal{O}(q^6) ~,
\end{equation}
where Einstein summation convention is used and
\begin{equation}
    M_{\mu\nu\lambda\rho}^{(1,4)} = -\frac{1}{N V_{\mathrm{u.c.}}} \sum_{\bm{k}} n' \left[ \frac{1}{3} (\partial_\mu \varepsilon_{\bm k})(\partial_\nu \partial_\lambda \partial_\rho \varepsilon_{\bm k}) + \frac{1}{\varepsilon_{\bm k}^2} (\partial_\mu \varepsilon_{\bm k})(\partial_\nu \varepsilon_{\bm k})(\partial_\lambda \varepsilon_{\bm k})(\partial_\rho \varepsilon_{\bm k}) \right]~.
\end{equation}
On the other hand, the third moment is given by
\begin{equation}
    M^{(3)}(\bm{q}) = q_\mu q_\nu q_\lambda q_\rho M_{\mu\nu\lambda\rho}^{(3,4)} + \mathcal{O}(q^6),
\end{equation}
where the rank-4 tensor is
\begin{equation}
    M_{\mu\nu\lambda\rho}^{(3,4)} = -\frac{4}{N V_{\mathrm{u.c.}}} \sum_{\bm{k}} n' (\partial_\mu \varepsilon_{\bm k})(\partial_\nu \varepsilon_{\bm k})(\partial_\lambda \varepsilon_{\bm k})(\partial_\rho \varepsilon_{\bm k}) ~.
\end{equation}

The $O_h$ symmetry group of the diamond lattice tightly constrains the form of rank-4 tensors. Defining the angular part of the third moment through $M^{(3)}(\bm{q}) = M_4^{(3)}(\hat{\bm{q}}) q^4 + \mathcal{O}(q^6)$, we find
\begin{equation}
    M_4^{(3)}(\hat{\bm{q}}) = 3 M_{xxyy}^{(3,4)} + \left( M_{xxxx}^{(3,4)} - 3 M_{xxyy}^{(3,4)} \right) \left[ \frac{q_x^4 + q_y^4 + q_z^4}{q^4} \right] ~.
\end{equation}
Note that $M_4^{(3)}(\hat{\bm{q}})$ is always positive. We apply the same procedure to $M^{(1)}(\bm{q})$.
The pair contribution $\chi^{(0), \rm{pair}}_{\rm QQ}$ is similarly expanded as
\begin{equation}
    \chi^{(0), \rm pair}_{QQ}(\bm{q},\omega) = - P_{xx} (\omega) q^{2} - P^{(4)}(\bm{\hat{q}}, \omega) q^4 + \mathcal{O}(q^4) ~,
\end{equation}
Therefore, the response function in the long-wavelength limit is
\begin{equation}
    \chi^{(0)}_{QQ}(\bm{q},\omega) = \left[ \frac{M_{xx}}{(\hbar\omega)^2} - P_2(\omega) \right] q^2 
    + \left[ \frac{M_4^{(1)}(\hat{\bm{q}})}{(\hbar\omega)^2} + \frac{M_4^{(3)}(\hat{\bm{q}})}{(\hbar\omega)^4} - P_4(\hat{\bm{q}},\omega) \right] q^4 + \mathcal{O}(q^6) ~,
\end{equation}
which is valid for $|\bm{q}| a J_\pm \ll \hbar\omega$ (scattering term) and $|\bm{q}| a J_\pm \ll 2\Delta - \hbar\omega$ (pair term).
Solving Eq.~\eqref{eq:coll_modes}, we find
\begin{equation}
    \omega_{\rm sp}(\bm{q}) = \Omega_{\rm sp} \left[1 + \frac{\mathcal{M}_4(\hat{\bm{q}})}{2 M_{xx} (1 + \eta)} \left(\frac{q}{\hbar \Omega_{\rm sp}} \right)^2 \right] + o(q^2)~,
\end{equation}
where $\Omega_{\rm sp}$ is the solution to Eq.~\eqref{eq:app_Omega_sp_renorm}, the effective fourth-order function is
\begin{equation}
    \mathcal{M}_4(\hat{\bm{q}}) \equiv M_4^{(3)}(\hat{\bm{q}}) + (\hbar\Omega_{\rm sp})^2\, M_4^{(1)}(\hat{\bm{q}}) - (\hbar\Omega_{\rm sp})^4\, P_4(\hat{\bm{q}},\Omega_{\rm sp})~,
\end{equation}
and 
\begin{equation}
    \eta = \frac{1}{2} \left. \frac{d\ln\epsilon_b}{d\ln\omega} \right|_{\Omega_{\rm sp}}~.
\end{equation} 
For the parameters considered in the main text, $\epsilon_{\rm b} \simeq 1$ and $\hbar \Omega_{\rm sp}/J_{zz} \lesssim 0.05$, meaning that $\eta \simeq 0$ and $\mathcal{M}(\bm{\hat{q}}) \simeq M^{(3)}_4 (\bm{\hat{q}})$, hence Eq.~\eqref{eq:omega_sp_dispersion}.
%
%

\section{\label{app:LTM} Linear tetrahedron method}
The linear tetrahedron method is an analytic technique used in solid-state physics to evaluate BZ integrals involving Dirac delta functions, such as the calculation of the density of states (DOS)~\cite{blochl1994}. It is employed to evaluate integrals of the form
\begin{equation}
    I(\varepsilon) = \frac{1}{V_G} \int_{\text{BZ}} g(\bm{k}) \delta(\varepsilon - \varepsilon_{\bm{k}}) \, \mathrm{d}^3\bm{k} ~,
\end{equation}
where $V_G$ is the volume of the BZ, $\varepsilon_{\bm{k}}$ is the energy dispersion, $g(\bm{k})$ is an arbitrary function, and $\varepsilon$ is the target energy. 

To numerically evaluate the integral $I(\varepsilon)$, the BZ is partitioned into cubes, each of which is subsequently divided into six tetrahedra with vertices on the corners of the cube. Within each individual tetrahedron, the energy dispersion $\varepsilon_{\bm{k}}$ and the function $g(\bm{k})$ are approximated as linear functions of the wavevector $\bm{k}$. We order the vertex energies such that $\varepsilon_0 \le \varepsilon_1 \le \varepsilon_2 \le \varepsilon_3$, and note that the isosurface $\varepsilon_{\bm{k}} = \varepsilon$ is a plane. The intersection of this plane with the tetrahedron, which we denote as $S(\varepsilon)$, can be either a triangle or a quadrilateral depending on the value of $\varepsilon$.

Exploiting the properties of the Dirac $\delta$-function, the integral over a single tetrahedron $T$ simplifies to an integral over this 2D surface $S(\varepsilon)$:
\begin{equation}
    I_T(\varepsilon) = \frac{1}{V_G}\int_{S(\varepsilon)} \frac{g(\bm{k})}{|\nabla \varepsilon_{\bm k}|} \, \mathrm{d}^2\bm{k} ~.
\end{equation}
Since $\varepsilon_{\bm k}$ is assumed to be linear inside the tetrahedron, its gradient is constant and can thus be factored out of the integral, yielding
\begin{equation}
    I_T(\varepsilon) = \frac{|S(\varepsilon)|}{V_G\,|\nabla \varepsilon|} \int_{S(\varepsilon)} \frac{\mathrm{d}^2\bm{k}}{|S(\varepsilon)|} g(\bm{k}) ~,
\end{equation}
where $|S(\varepsilon)|$ denotes the area of the intersection $S(\varepsilon)$. The prefactor before the integral represents the tetrahedron's geometric contribution to the DOS, which we denote as $D_T (\varepsilon)$.
Because $g(\bm{k})$ is also a linear function of the wavevector, the integral can be moved inside its argument, yielding:
\begin{equation}
    I_T(\varepsilon) = D_T (\varepsilon) g(\bm{k}_c) ~,    
\end{equation}
where we have defined the centroid
\begin{equation}
    \bm{k}_c = \int_{S(\varepsilon)} \frac{\mathrm{d}^2\bm{k}}{|S(\varepsilon)|} \bm{k} ~.
\end{equation}

Any wavevector inside the tetrahedron can be expressed in barycentric coordinates as $\bm{k} = \sum_{i = 0}^{3} \lambda_i \bm{k}_i$, where $\bm{k}_i$ is the wavevector associated with the vertex $i$ of the tetrahedron and $\sum_i \lambda_i = 1$.
Using the linearity of $g$, the contribution of the tetrahedron $T$ to $I(\varepsilon)$ takes the form
\begin{equation}
    I_T(\varepsilon) = D_T (\varepsilon) \sum_{i = 0}^{3} \lambda_i^c g_i ~,
\end{equation}
where $\lambda_i^c$ are the barycentric coordinates of the centroid and $g_i \equiv g(\bm{k}_i)$ is the function evaluated at the vertex $i$.
To provide more explicit formulae, we must first determine the precise geometry of the surface $S(\varepsilon)$. In the following, we adopt the shorthand notation $\varepsilon_{ij} \equiv \varepsilon_i - \varepsilon_j$.
There are five distinct cases:
\begin{enumerate}
    \item $\varepsilon \le \varepsilon_0$: the isosurface does not intersect the tetrahedron, hence $I_T(\varepsilon) = 0$.
    \item $\varepsilon_0 < \varepsilon \le \varepsilon_1$: the isosurface cuts through the three edges extending from vertex 0, resulting in a triangular cross-section. Through straightforward algebra, the DOS contribution is found to be
    \begin{equation}
        D_T(\varepsilon) = \frac{V_T}{V_G} \frac{3 (\varepsilon - \varepsilon_0)^2}{\varepsilon_{10}\varepsilon_{20}\varepsilon_{30}} ~,
    \end{equation}
    where $V_T$ is the volume of the tetrahedron.
    The barycentric coordinates of the centroid are given by the average of the barycentric coordinates of the triangle's three vertices. These can be easily determined; for instance, the energy on the edge $\overline{01}$ varies linearly as $\varepsilon(t) = \varepsilon_0 + \varepsilon_{10} t $. Consequently, the barycentric coordinates of the vertex belonging to this edge are simply $(1-c_1, c_1, 0, 0)$, where $c_1 = \frac{\varepsilon - \varepsilon_0}{\varepsilon_{10}}$ is such that $\varepsilon(c_1) = \varepsilon$.

    \item $\varepsilon_1 < \varepsilon \le \varepsilon_2$: the isosurface intersects four edges, forming a quadrilateral. The DOS contribution in this case is
    \begin{equation}
    D_T(\varepsilon) = \frac{V_T}{V_G} \frac{3}{\varepsilon_{30}\varepsilon_{20}} \left[\vphantom{\sum} \varepsilon_{10} + 2(\varepsilon - \varepsilon_1) - \frac{\varepsilon_{20} + \varepsilon_{31}}{\varepsilon_{21}\varepsilon_{31}} (\varepsilon - \varepsilon_1)^2 \right] ~.
\end{equation}
    The calculation of the centroid can be carried out by dividing the quadrilateral into two triangles, and then taking the area-weighted average of their respective centroids.
    
    \item $\varepsilon_2 < \varepsilon \le \varepsilon_3$: the isosurface isolates vertex 3, forming another triangular cross-section. The DOS contribution in this case is
    \begin{equation}
        D_T(\varepsilon) = \frac{V_T}{V_G} \frac{3 (\varepsilon_3 - \varepsilon)^2}{\varepsilon_{30}\varepsilon_{31}\varepsilon_{32}} ~.
    \end{equation}
    This case is analogous to the second case ($\varepsilon_0 < \varepsilon \le \varepsilon_1$).
    
    \item $\varepsilon_3 \le \varepsilon$: the isosurface does not intersect the tetrahedron and $I_T(\varepsilon) = 0$, analogously to the first case.
\end{enumerate}
%
%
\SMbibstart

\SMbibend


\begin{thebibliography}{43}%
\makeatletter
\providecommand \@ifxundefined [1]{%
 \@ifx{#1\undefined}
}%
\providecommand \@ifnum [1]{%
 \ifnum #1\expandafter \@firstoftwo
 \else \expandafter \@secondoftwo
 \fi
}%
\providecommand \@ifx [1]{%
 \ifx #1\expandafter \@firstoftwo
 \else \expandafter \@secondoftwo
 \fi
}%
\providecommand \natexlab [1]{#1}%
\providecommand \enquote  [1]{``#1''}%
\providecommand \bibnamefont  [1]{#1}%
\providecommand \bibfnamefont [1]{#1}%
\providecommand \citenamefont [1]{#1}%
\providecommand \href@noop [0]{\@secondoftwo}%
\providecommand \href [0]{\begingroup \@sanitize@url \@href}%
\providecommand \@href[1]{\@@startlink{#1}\@@href}%
\providecommand \@@href[1]{\endgroup#1\@@endlink}%
\providecommand \@sanitize@url [0]{\catcode `\\12\catcode `\$12\catcode `\&12\catcode `\#12\catcode `\^12\catcode `\_12\catcode `\%12\relax}%
\providecommand \@@startlink[1]{}%
\providecommand \@@endlink[0]{}%
\providecommand \url  [0]{\begingroup\@sanitize@url \@url }%
\providecommand \@url [1]{\endgroup\@href {#1}{\urlprefix }}%
\providecommand \urlprefix  [0]{URL }%
\providecommand \Eprint [0]{\href }%
\providecommand \doibase [0]{https://doi.org/}%
\providecommand \selectlanguage [0]{\@gobble}%
\providecommand \bibinfo  [0]{\@secondoftwo}%
\providecommand \bibfield  [0]{\@secondoftwo}%
\providecommand \translation [1]{[#1]}%
\providecommand \BibitemOpen [0]{}%
\providecommand \bibitemStop [0]{}%
\providecommand \bibitemNoStop [0]{.\EOS\space}%
\providecommand \EOS [0]{\spacefactor3000\relax}%
\providecommand \BibitemShut  [1]{\csname bibitem#1\endcsname}%
\let\auto@bib@innerbib\@empty
\bibitem [{\citenamefont {Udagawa}\ and\ \citenamefont {Jaubert}(2021)}]{udagawa2021}%
  \BibitemOpen
  \bibinfo {editor} {\bibfnamefont {M.}~\bibnamefont {Udagawa}}\ and\ \bibinfo {editor} {\bibfnamefont {L.}~\bibnamefont {Jaubert}},\ eds.,\ \href {https://doi.org/10.1007/978-3-030-70860-3} {\emph {\bibinfo {title} {Spin Ice}}},\ \bibinfo {series} {Springer Series in Solid-State Sciences}, Vol.\ \bibinfo {volume} {197}\ (\bibinfo  {publisher} {Springer},\ \bibinfo {address} {Cham},\ \bibinfo {year} {2021})\BibitemShut {NoStop}%
\bibitem [{\citenamefont {Castelnovo}\ \emph {et~al.}(2012)\citenamefont {Castelnovo}, \citenamefont {Moessner},\ and\ \citenamefont {Sondhi}}]{castelnovo2012}%
  \BibitemOpen
  \bibfield  {author} {\bibinfo {author} {\bibfnamefont {C.}~\bibnamefont {Castelnovo}}, \bibinfo {author} {\bibfnamefont {R.}~\bibnamefont {Moessner}},\ and\ \bibinfo {author} {\bibfnamefont {S.~L.}\ \bibnamefont {Sondhi}},\ }\bibfield  {title} {\bibinfo {title} {Spin ice, fractionalization, and topological order},\ }\href {https://doi.org/10.1146/annurev-conmatphys-020911-125058} {\bibfield  {journal} {\bibinfo  {journal} {Annu. Rev. Condens. Matter Phys.}\ }\textbf {\bibinfo {volume} {3}},\ \bibinfo {pages} {35} (\bibinfo {year} {2012})}\BibitemShut {NoStop}%
\bibitem [{\citenamefont {Bramwell}\ \emph {et~al.}(2009)\citenamefont {Bramwell}, \citenamefont {Giblin}, \citenamefont {Calder}, \citenamefont {Aldus}, \citenamefont {Prabhakaran},\ and\ \citenamefont {Fennell}}]{Bramwell2009}%
  \BibitemOpen
  \bibfield  {author} {\bibinfo {author} {\bibfnamefont {S.~T.}\ \bibnamefont {Bramwell}}, \bibinfo {author} {\bibfnamefont {S.~R.}\ \bibnamefont {Giblin}}, \bibinfo {author} {\bibfnamefont {S.}~\bibnamefont {Calder}}, \bibinfo {author} {\bibfnamefont {R.}~\bibnamefont {Aldus}}, \bibinfo {author} {\bibfnamefont {D.}~\bibnamefont {Prabhakaran}},\ and\ \bibinfo {author} {\bibfnamefont {T.}~\bibnamefont {Fennell}},\ }\bibfield  {title} {\bibinfo {title} {Measurement of the charge and current of magnetic monopoles in spin ice},\ }\href {https://doi.org/10.1038/nature08500} {\bibfield  {journal} {\bibinfo  {journal} {Nature}\ }\textbf {\bibinfo {volume} {461}},\ \bibinfo {pages} {956} (\bibinfo {year} {2009})}\BibitemShut {NoStop}%
\bibitem [{\citenamefont {Morris}\ \emph {et~al.}(2009)\citenamefont {Morris}, \citenamefont {Tennant}, \citenamefont {Grigera}, \citenamefont {Klemke}, \citenamefont {Castelnovo}, \citenamefont {Moessner}, \citenamefont {Czternasty}, \citenamefont {Meissner}, \citenamefont {Rule}, \citenamefont {Hoffmann}, \citenamefont {Kiefer}, \citenamefont {Gerischer}, \citenamefont {Slobinsky},\ and\ \citenamefont {Perry}}]{Morris2009}%
  \BibitemOpen
  \bibfield  {author} {\bibinfo {author} {\bibfnamefont {D.~J.~P.}\ \bibnamefont {Morris}}, \bibinfo {author} {\bibfnamefont {D.~A.}\ \bibnamefont {Tennant}}, \bibinfo {author} {\bibfnamefont {S.~A.}\ \bibnamefont {Grigera}}, \bibinfo {author} {\bibfnamefont {B.}~\bibnamefont {Klemke}}, \bibinfo {author} {\bibfnamefont {C.}~\bibnamefont {Castelnovo}}, \bibinfo {author} {\bibfnamefont {R.}~\bibnamefont {Moessner}}, \bibinfo {author} {\bibfnamefont {C.}~\bibnamefont {Czternasty}}, \bibinfo {author} {\bibfnamefont {M.}~\bibnamefont {Meissner}}, \bibinfo {author} {\bibfnamefont {K.~C.}\ \bibnamefont {Rule}}, \bibinfo {author} {\bibfnamefont {J.-U.}\ \bibnamefont {Hoffmann}}, \bibinfo {author} {\bibfnamefont {K.}~\bibnamefont {Kiefer}}, \bibinfo {author} {\bibfnamefont {S.}~\bibnamefont {Gerischer}}, \bibinfo {author} {\bibfnamefont {D.}~\bibnamefont {Slobinsky}},\ and\ \bibinfo {author} {\bibfnamefont {R.~S.}\ \bibnamefont {Perry}},\ }\bibfield  {title} {\bibinfo {title} {{Dirac} strings and magnetic monopoles in
  the spin ice {Dy$_2$Ti$_2$O$_7$}},\ }\href {https://doi.org/10.1126/science.1178868} {\bibfield  {journal} {\bibinfo  {journal} {Science}\ }\textbf {\bibinfo {volume} {326}},\ \bibinfo {pages} {411} (\bibinfo {year} {2009})}\BibitemShut {NoStop}%
\bibitem [{\citenamefont {Ryzhkin}(2005)}]{Ryzhkin2005}%
  \BibitemOpen
  \bibfield  {author} {\bibinfo {author} {\bibfnamefont {I.~A.}\ \bibnamefont {Ryzhkin}},\ }\bibfield  {title} {\bibinfo {title} {Magnetic relaxation in rare-earth oxide pyrochlores},\ }\href {https://doi.org/10.1134/1.2103216} {\bibfield  {journal} {\bibinfo  {journal} {J. Exp. Theor. Phys.}\ }\textbf {\bibinfo {volume} {101}},\ \bibinfo {pages} {481} (\bibinfo {year} {2005})}\BibitemShut {NoStop}%
\bibitem [{\citenamefont {Castelnovo}\ \emph {et~al.}(2008)\citenamefont {Castelnovo}, \citenamefont {Moessner},\ and\ \citenamefont {Sondhi}}]{castelnovo2008}%
  \BibitemOpen
  \bibfield  {author} {\bibinfo {author} {\bibfnamefont {C.}~\bibnamefont {Castelnovo}}, \bibinfo {author} {\bibfnamefont {R.}~\bibnamefont {Moessner}},\ and\ \bibinfo {author} {\bibfnamefont {S.~L.}\ \bibnamefont {Sondhi}},\ }\bibfield  {title} {\bibinfo {title} {Magnetic monopoles in spin ice},\ }\href {https://doi.org/10.1038/nature06433} {\bibfield  {journal} {\bibinfo  {journal} {Nature}\ }\textbf {\bibinfo {volume} {451}},\ \bibinfo {pages} {42} (\bibinfo {year} {2008})}\BibitemShut {NoStop}%
\bibitem [{\citenamefont {Jaubert}\ and\ \citenamefont {Holdsworth}(2009)}]{Jaubert2009}%
  \BibitemOpen
  \bibfield  {author} {\bibinfo {author} {\bibfnamefont {L.~D.~C.}\ \bibnamefont {Jaubert}}\ and\ \bibinfo {author} {\bibfnamefont {P.~C.~W.}\ \bibnamefont {Holdsworth}},\ }\bibfield  {title} {\bibinfo {title} {Signature of magnetic monopole and {Dirac} string dynamics in spin ice},\ }\href {https://doi.org/10.1038/nphys1227} {\bibfield  {journal} {\bibinfo  {journal} {Nat. Phys.}\ }\textbf {\bibinfo {volume} {5}},\ \bibinfo {pages} {258} (\bibinfo {year} {2009})}\BibitemShut {NoStop}%
\bibitem [{\citenamefont {Hall{\'e}n}\ \emph {et~al.}(2022)\citenamefont {Hall{\'e}n}, \citenamefont {Grigera}, \citenamefont {Tennant}, \citenamefont {Castelnovo},\ and\ \citenamefont {Moessner}}]{Hallen2022}%
  \BibitemOpen
  \bibfield  {author} {\bibinfo {author} {\bibfnamefont {J.~N.}\ \bibnamefont {Hall{\'e}n}}, \bibinfo {author} {\bibfnamefont {S.~A.}\ \bibnamefont {Grigera}}, \bibinfo {author} {\bibfnamefont {D.~A.}\ \bibnamefont {Tennant}}, \bibinfo {author} {\bibfnamefont {C.}~\bibnamefont {Castelnovo}},\ and\ \bibinfo {author} {\bibfnamefont {R.}~\bibnamefont {Moessner}},\ }\bibfield  {title} {\bibinfo {title} {Dynamical fractal and anomalous noise in a clean magnetic crystal},\ }\href {https://doi.org/10.1126/science.add1644} {\bibfield  {journal} {\bibinfo  {journal} {Science}\ }\textbf {\bibinfo {volume} {378}},\ \bibinfo {pages} {1218} (\bibinfo {year} {2022})}\BibitemShut {NoStop}%
\bibitem [{\citenamefont {Rau}\ and\ \citenamefont {Gingras}(2019)}]{Rau2019}%
  \BibitemOpen
  \bibfield  {author} {\bibinfo {author} {\bibfnamefont {J.~G.}\ \bibnamefont {Rau}}\ and\ \bibinfo {author} {\bibfnamefont {M.~J.~P.}\ \bibnamefont {Gingras}},\ }\bibfield  {title} {\bibinfo {title} {Frustrated quantum rare-earth pyrochlores},\ }\href {https://doi.org/10.1146/annurev-conmatphys-022317-110520} {\bibfield  {journal} {\bibinfo  {journal} {Annu. Rev. Condens. Matter Phys.}\ }\textbf {\bibinfo {volume} {10}},\ \bibinfo {pages} {357} (\bibinfo {year} {2019})}\BibitemShut {NoStop}%
\bibitem [{\citenamefont {Smith}\ \emph {et~al.}(2025)\citenamefont {Smith}, \citenamefont {Lhotel}, \citenamefont {Petit},\ and\ \citenamefont {Gaulin}}]{smith2025}%
  \BibitemOpen
  \bibfield  {author} {\bibinfo {author} {\bibfnamefont {E.~M.}\ \bibnamefont {Smith}}, \bibinfo {author} {\bibfnamefont {E.}~\bibnamefont {Lhotel}}, \bibinfo {author} {\bibfnamefont {S.}~\bibnamefont {Petit}},\ and\ \bibinfo {author} {\bibfnamefont {B.~D.}\ \bibnamefont {Gaulin}},\ }\bibfield  {title} {\bibinfo {title} {Experimental insights into quantum spin ice physics in dipole--octupole pyrochlore magnets},\ }\href {https://doi.org/10.1146/annurev-conmatphys-041124-015101} {\bibfield  {journal} {\bibinfo  {journal} {Annu. Rev. Condens. Matter Phys.}\ }\textbf {\bibinfo {volume} {16}},\ \bibinfo {pages} {387} (\bibinfo {year} {2025})}\BibitemShut {NoStop}%
\bibitem [{Note1()}]{Note1}%
  \BibitemOpen
  \bibinfo {note} {Not necessarily dipolar, see e.g., Refs.~\protect \rev@citealp {Rau2019,smith2025}.}\BibitemShut {Stop}%
\bibitem [{\citenamefont {Khomskii}(2012)}]{Khomskii2012}%
  \BibitemOpen
  \bibfield  {author} {\bibinfo {author} {\bibfnamefont {D.~I.}\ \bibnamefont {Khomskii}},\ }\bibfield  {title} {\bibinfo {title} {Electric dipoles on magnetic monopoles in spin ice},\ }\href {https://doi.org/10.1038/ncomms1904} {\bibfield  {journal} {\bibinfo  {journal} {Nat. Commun.}\ }\textbf {\bibinfo {volume} {3}},\ \bibinfo {pages} {904} (\bibinfo {year} {2012})}\BibitemShut {NoStop}%
\bibitem [{\citenamefont {Naik}\ \emph {et~al.}(2026)\citenamefont {Naik}, \citenamefont {Hall{\'e}n}, \citenamefont {Jayarama}, \citenamefont {Moessner},\ and\ \citenamefont {Laumann}}]{Gautam2026}%
  \BibitemOpen
  \bibfield  {author} {\bibinfo {author} {\bibfnamefont {G.~K.}\ \bibnamefont {Naik}}, \bibinfo {author} {\bibfnamefont {J.~N.}\ \bibnamefont {Hall{\'e}n}}, \bibinfo {author} {\bibfnamefont {N.~C.}\ \bibnamefont {Jayarama}}, \bibinfo {author} {\bibfnamefont {R.}~\bibnamefont {Moessner}},\ and\ \bibinfo {author} {\bibfnamefont {C.~R.}\ \bibnamefont {Laumann}},\ }\bibfield  {title} {\bibinfo {title} {Hearing the light: Stray-field noise from the emergent photon in quantum spin ice},\ }\href {https://doi.org/10.1103/s9bc-jcs9} {\bibfield  {journal} {\bibinfo  {journal} {Phys. Rev. Lett.}\ }\textbf {\bibinfo {volume} {136}},\ \bibinfo {pages} {256705} (\bibinfo {year} {2026})}\BibitemShut {NoStop}%
\bibitem [{\citenamefont {Bovo}\ \emph {et~al.}(2013)\citenamefont {Bovo}, \citenamefont {Bloxsom}, \citenamefont {Prabhakaran}, \citenamefont {Aeppli},\ and\ \citenamefont {Bramwell}}]{Bovo2013}%
  \BibitemOpen
  \bibfield  {author} {\bibinfo {author} {\bibfnamefont {L.}~\bibnamefont {Bovo}}, \bibinfo {author} {\bibfnamefont {J.~A.}\ \bibnamefont {Bloxsom}}, \bibinfo {author} {\bibfnamefont {D.}~\bibnamefont {Prabhakaran}}, \bibinfo {author} {\bibfnamefont {G.}~\bibnamefont {Aeppli}},\ and\ \bibinfo {author} {\bibfnamefont {S.~T.}\ \bibnamefont {Bramwell}},\ }\bibfield  {title} {\bibinfo {title} {Brownian motion and quantum dynamics of magnetic monopoles in spin ice},\ }\href {https://doi.org/10.1038/ncomms2551} {\bibfield  {journal} {\bibinfo  {journal} {Nat. Commun.}\ }\textbf {\bibinfo {volume} {4}},\ \bibinfo {pages} {1535} (\bibinfo {year} {2013})}\BibitemShut {NoStop}%
\bibitem [{\citenamefont {Dusad}\ \emph {et~al.}(2019)\citenamefont {Dusad}, \citenamefont {Kirschner}, \citenamefont {Hoke}, \citenamefont {Roberts}, \citenamefont {Eyal}, \citenamefont {Flicker}, \citenamefont {Luke}, \citenamefont {Blundell},\ and\ \citenamefont {Davis}}]{Dusad2019}%
  \BibitemOpen
  \bibfield  {author} {\bibinfo {author} {\bibfnamefont {R.}~\bibnamefont {Dusad}}, \bibinfo {author} {\bibfnamefont {F.~K.~K.}\ \bibnamefont {Kirschner}}, \bibinfo {author} {\bibfnamefont {J.~C.}\ \bibnamefont {Hoke}}, \bibinfo {author} {\bibfnamefont {B.~R.}\ \bibnamefont {Roberts}}, \bibinfo {author} {\bibfnamefont {A.}~\bibnamefont {Eyal}}, \bibinfo {author} {\bibfnamefont {F.}~\bibnamefont {Flicker}}, \bibinfo {author} {\bibfnamefont {G.~M.}\ \bibnamefont {Luke}}, \bibinfo {author} {\bibfnamefont {S.~J.}\ \bibnamefont {Blundell}},\ and\ \bibinfo {author} {\bibfnamefont {J.~C.~S.}\ \bibnamefont {Davis}},\ }\bibfield  {title} {\bibinfo {title} {Magnetic monopole noise},\ }\href {https://doi.org/10.1038/s41586-019-1358-1} {\bibfield  {journal} {\bibinfo  {journal} {Nature}\ }\textbf {\bibinfo {volume} {571}},\ \bibinfo {pages} {234} (\bibinfo {year} {2019})}\BibitemShut {NoStop}%
\bibitem [{\citenamefont {Goryca}\ \emph {et~al.}(2021)\citenamefont {Goryca}, \citenamefont {Zhang}, \citenamefont {Li}, \citenamefont {Balk}, \citenamefont {Watts}, \citenamefont {Leighton}, \citenamefont {Nisoli}, \citenamefont {Schiffer},\ and\ \citenamefont {Crooker}}]{Goryca2021}%
  \BibitemOpen
  \bibfield  {author} {\bibinfo {author} {\bibfnamefont {M.}~\bibnamefont {Goryca}}, \bibinfo {author} {\bibfnamefont {X.}~\bibnamefont {Zhang}}, \bibinfo {author} {\bibfnamefont {J.}~\bibnamefont {Li}}, \bibinfo {author} {\bibfnamefont {A.~L.}\ \bibnamefont {Balk}}, \bibinfo {author} {\bibfnamefont {J.~D.}\ \bibnamefont {Watts}}, \bibinfo {author} {\bibfnamefont {C.}~\bibnamefont {Leighton}}, \bibinfo {author} {\bibfnamefont {C.}~\bibnamefont {Nisoli}}, \bibinfo {author} {\bibfnamefont {P.}~\bibnamefont {Schiffer}},\ and\ \bibinfo {author} {\bibfnamefont {S.~A.}\ \bibnamefont {Crooker}},\ }\bibfield  {title} {\bibinfo {title} {Field-induced magnetic monopole plasma in artificial spin ice},\ }\href {https://doi.org/10.1103/PhysRevX.11.011042} {\bibfield  {journal} {\bibinfo  {journal} {Phys. Rev. X}\ }\textbf {\bibinfo {volume} {11}},\ \bibinfo {pages} {011042} (\bibinfo {year} {2021})}\BibitemShut {NoStop}%
\bibitem [{\citenamefont {Billington}\ \emph {et~al.}(2025)\citenamefont {Billington}, \citenamefont {Riordan}, \citenamefont {Cafolla-Ward}, \citenamefont {Wilson}, \citenamefont {Lhotel}, \citenamefont {Paulsen}, \citenamefont {Prabhakaran}, \citenamefont {Bramwell}, \citenamefont {Flicker},\ and\ \citenamefont {Giblin}}]{Billington2025}%
  \BibitemOpen
  \bibfield  {author} {\bibinfo {author} {\bibfnamefont {D.}~\bibnamefont {Billington}}, \bibinfo {author} {\bibfnamefont {E.}~\bibnamefont {Riordan}}, \bibinfo {author} {\bibfnamefont {C.}~\bibnamefont {Cafolla-Ward}}, \bibinfo {author} {\bibfnamefont {J.}~\bibnamefont {Wilson}}, \bibinfo {author} {\bibfnamefont {E.}~\bibnamefont {Lhotel}}, \bibinfo {author} {\bibfnamefont {C.}~\bibnamefont {Paulsen}}, \bibinfo {author} {\bibfnamefont {D.}~\bibnamefont {Prabhakaran}}, \bibinfo {author} {\bibfnamefont {S.~T.}\ \bibnamefont {Bramwell}}, \bibinfo {author} {\bibfnamefont {F.}~\bibnamefont {Flicker}},\ and\ \bibinfo {author} {\bibfnamefont {S.~R.}\ \bibnamefont {Giblin}},\ }\bibfield  {title} {\bibinfo {title} {Power spectrum of magnetic relaxation in spin ice: Anomalous diffusion in a {Coulomb} fluid},\ }\href {https://doi.org/10.1103/9ttp-n3p5} {\bibfield  {journal} {\bibinfo  {journal} {Phys. Rev. B}\ }\textbf {\bibinfo {volume} {112}},\ \bibinfo {pages} {L020503} (\bibinfo {year} {2025})}\BibitemShut
  {NoStop}%
\bibitem [{Note2()}]{Note2}%
  \BibitemOpen
  \bibinfo {note} {Technically the coupling is between the external $\protect \bm {B}$ and the local divergence of the magnetic dipole moments of the spins, $\protect \tilde {q}_e$~\cite {castelnovo2008}, which is proportional to the emergent electric gauge charge $q_e$.}\BibitemShut {Stop}%
\bibitem [{\citenamefont {Koley}\ \emph {et~al.}(2026)\citenamefont {Koley}, \citenamefont {Moitra},\ and\ \citenamefont {Villadiego}}]{Koley2026}%
  \BibitemOpen
  \bibfield  {author} {\bibinfo {author} {\bibfnamefont {A.}~\bibnamefont {Koley}}, \bibinfo {author} {\bibfnamefont {S.}~\bibnamefont {Moitra}},\ and\ \bibinfo {author} {\bibfnamefont {I.~S.}\ \bibnamefont {Villadiego}},\ }\href@noop {} {\bibinfo {title} {The monopole plasma resonance: a smoking gun of {3D $U(1)$} quantum spin liquids}} (\bibinfo {year} {2026}),\ \Eprint {https://arxiv.org/abs/2607.08826} {arXiv:2607.08826 [cond-mat.str-el]} \BibitemShut {NoStop}%
\bibitem [{\citenamefont {Udagawa}\ and\ \citenamefont {Moessner}(2019)}]{Udagawa2019}%
  \BibitemOpen
  \bibfield  {author} {\bibinfo {author} {\bibfnamefont {M.}~\bibnamefont {Udagawa}}\ and\ \bibinfo {author} {\bibfnamefont {R.}~\bibnamefont {Moessner}},\ }\bibfield  {title} {\bibinfo {title} {Spectrum of itinerant fractional excitations in quantum spin ice},\ }\href {https://doi.org/10.1103/PhysRevLett.122.117201} {\bibfield  {journal} {\bibinfo  {journal} {Phys. Rev. Lett.}\ }\textbf {\bibinfo {volume} {122}},\ \bibinfo {pages} {117201} (\bibinfo {year} {2019})}\BibitemShut {NoStop}%
\bibitem [{\citenamefont {Stern}\ \emph {et~al.}(2021)\citenamefont {Stern}, \citenamefont {Castelnovo}, \citenamefont {Moessner}, \citenamefont {Oganesyan},\ and\ \citenamefont {Gopalakrishnan}}]{Stern2021}%
  \BibitemOpen
  \bibfield  {author} {\bibinfo {author} {\bibfnamefont {M.}~\bibnamefont {Stern}}, \bibinfo {author} {\bibfnamefont {C.}~\bibnamefont {Castelnovo}}, \bibinfo {author} {\bibfnamefont {R.}~\bibnamefont {Moessner}}, \bibinfo {author} {\bibfnamefont {V.}~\bibnamefont {Oganesyan}},\ and\ \bibinfo {author} {\bibfnamefont {S.}~\bibnamefont {Gopalakrishnan}},\ }\bibfield  {title} {\bibinfo {title} {Quantum percolation of monopole paths and the response of quantum spin ice},\ }\href {https://doi.org/10.1103/PhysRevB.104.115114} {\bibfield  {journal} {\bibinfo  {journal} {Phys. Rev. B}\ }\textbf {\bibinfo {volume} {104}},\ \bibinfo {pages} {115114} (\bibinfo {year} {2021})}\BibitemShut {NoStop}%
\bibitem [{\citenamefont {Pace}\ \emph {et~al.}(2021)\citenamefont {Pace}, \citenamefont {Morampudi}, \citenamefont {Moessner},\ and\ \citenamefont {Laumann}}]{Pace2021}%
  \BibitemOpen
  \bibfield  {author} {\bibinfo {author} {\bibfnamefont {S.~D.}\ \bibnamefont {Pace}}, \bibinfo {author} {\bibfnamefont {S.~C.}\ \bibnamefont {Morampudi}}, \bibinfo {author} {\bibfnamefont {R.}~\bibnamefont {Moessner}},\ and\ \bibinfo {author} {\bibfnamefont {C.~R.}\ \bibnamefont {Laumann}},\ }\bibfield  {title} {\bibinfo {title} {Emergent fine structure constant of quantum spin ice is large},\ }\href {https://doi.org/10.1103/PhysRevLett.127.117205} {\bibfield  {journal} {\bibinfo  {journal} {Phys. Rev. Lett.}\ }\textbf {\bibinfo {volume} {127}},\ \bibinfo {pages} {117205} (\bibinfo {year} {2021})}\BibitemShut {NoStop}%
\bibitem [{\citenamefont {Morampudi}\ \emph {et~al.}(2020)\citenamefont {Morampudi}, \citenamefont {Wilczek},\ and\ \citenamefont {Laumann}}]{Morampudi2020}%
  \BibitemOpen
  \bibfield  {author} {\bibinfo {author} {\bibfnamefont {S.~C.}\ \bibnamefont {Morampudi}}, \bibinfo {author} {\bibfnamefont {F.}~\bibnamefont {Wilczek}},\ and\ \bibinfo {author} {\bibfnamefont {C.~R.}\ \bibnamefont {Laumann}},\ }\bibfield  {title} {\bibinfo {title} {Spectroscopy of spinons in {Coulomb} quantum spin liquids},\ }\href {https://doi.org/10.1103/PhysRevLett.124.097204} {\bibfield  {journal} {\bibinfo  {journal} {Phys. Rev. Lett.}\ }\textbf {\bibinfo {volume} {124}},\ \bibinfo {pages} {097204} (\bibinfo {year} {2020})}\BibitemShut {NoStop}%
\bibitem [{\citenamefont {Savary}\ and\ \citenamefont {Balents}(2012)}]{balents2011}%
  \BibitemOpen
  \bibfield  {author} {\bibinfo {author} {\bibfnamefont {L.}~\bibnamefont {Savary}}\ and\ \bibinfo {author} {\bibfnamefont {L.}~\bibnamefont {Balents}},\ }\bibfield  {title} {\bibinfo {title} {{Coulombic} quantum liquids in spin-$1/2$ pyrochlores},\ }\href {https://doi.org/10.1103/PhysRevLett.108.037202} {\bibfield  {journal} {\bibinfo  {journal} {Phys. Rev. Lett.}\ }\textbf {\bibinfo {volume} {108}},\ \bibinfo {pages} {037202} (\bibinfo {year} {2012})}\BibitemShut {NoStop}%
\bibitem [{\citenamefont {Giuliani}\ and\ \citenamefont {Vignale}(2005)}]{giuliani2005}%
  \BibitemOpen
  \bibfield  {author} {\bibinfo {author} {\bibfnamefont {G.~F.}\ \bibnamefont {Giuliani}}\ and\ \bibinfo {author} {\bibfnamefont {G.}~\bibnamefont {Vignale}},\ }\href {https://doi.org/10.1017/CBO9780511619915} {\emph {\bibinfo {title} {Quantum Theory of the Electron Liquid}}}\ (\bibinfo  {publisher} {Cambridge University Press},\ \bibinfo {address} {Cambridge},\ \bibinfo {year} {2005})\BibitemShut {NoStop}%
\bibitem [{\citenamefont {Maier}(2007)}]{maier2007}%
  \BibitemOpen
  \bibfield  {author} {\bibinfo {author} {\bibfnamefont {S.~A.}\ \bibnamefont {Maier}},\ }\href {https://doi.org/10.1007/0-387-37825-1} {\emph {\bibinfo {title} {Plasmonics: Fundamentals and Applications}}}\ (\bibinfo  {publisher} {Springer},\ \bibinfo {address} {New York},\ \bibinfo {year} {2007})\BibitemShut {NoStop}%
\bibitem [{\citenamefont {Grigorenko}\ \emph {et~al.}(2012)\citenamefont {Grigorenko}, \citenamefont {Polini},\ and\ \citenamefont {Novoselov}}]{Grigorenko2012}%
  \BibitemOpen
  \bibfield  {author} {\bibinfo {author} {\bibfnamefont {A.~N.}\ \bibnamefont {Grigorenko}}, \bibinfo {author} {\bibfnamefont {M.}~\bibnamefont {Polini}},\ and\ \bibinfo {author} {\bibfnamefont {K.~S.}\ \bibnamefont {Novoselov}},\ }\bibfield  {title} {\bibinfo {title} {Graphene plasmonics},\ }\href {https://doi.org/10.1038/nphoton.2012.262} {\bibfield  {journal} {\bibinfo  {journal} {Nat. Photon.}\ }\textbf {\bibinfo {volume} {6}},\ \bibinfo {pages} {749} (\bibinfo {year} {2012})}\BibitemShut {NoStop}%
\bibitem [{\citenamefont {Fetter}\ \emph {et~al.}(1989)\citenamefont {Fetter}, \citenamefont {Hanna},\ and\ \citenamefont {Laughlin}}]{fetter1989}%
  \BibitemOpen
  \bibfield  {author} {\bibinfo {author} {\bibfnamefont {A.~L.}\ \bibnamefont {Fetter}}, \bibinfo {author} {\bibfnamefont {C.~B.}\ \bibnamefont {Hanna}},\ and\ \bibinfo {author} {\bibfnamefont {R.~B.}\ \bibnamefont {Laughlin}},\ }\bibfield  {title} {\bibinfo {title} {Random-phase approximation in the fractional-statistics gas},\ }\href {https://doi.org/10.1103/PhysRevB.39.9679} {\bibfield  {journal} {\bibinfo  {journal} {Phys. Rev. B}\ }\textbf {\bibinfo {volume} {39}},\ \bibinfo {pages} {9679} (\bibinfo {year} {1989})}\BibitemShut {NoStop}%
\bibitem [{\citenamefont {Fetter}\ \emph {et~al.}(1991)\citenamefont {Fetter}, \citenamefont {Hanna},\ and\ \citenamefont {Laughlin}}]{fetter1991}%
  \BibitemOpen
  \bibfield  {author} {\bibinfo {author} {\bibfnamefont {A.~L.}\ \bibnamefont {Fetter}}, \bibinfo {author} {\bibfnamefont {C.~B.}\ \bibnamefont {Hanna}},\ and\ \bibinfo {author} {\bibfnamefont {R.~B.}\ \bibnamefont {Laughlin}},\ }\bibfield  {title} {\bibinfo {title} {Anyons and superconductivity: Random phase approximation},\ }\href {https://doi.org/10.1142/S0217979291001097} {\bibfield  {journal} {\bibinfo  {journal} {Int. J. Mod. Phys. B}\ }\textbf {\bibinfo {volume} {05}},\ \bibinfo {pages} {2751} (\bibinfo {year} {1991})}\BibitemShut {NoStop}%
\bibitem [{\citenamefont {Altland}\ and\ \citenamefont {Simons}(2023)}]{atlandsimmons}%
  \BibitemOpen
  \bibfield  {author} {\bibinfo {author} {\bibfnamefont {A.}~\bibnamefont {Altland}}\ and\ \bibinfo {author} {\bibfnamefont {B.}~\bibnamefont {Simons}},\ }\href {https://doi.org/10.1017/9781108781244} {\emph {\bibinfo {title} {Condensed Matter Field Theory}}}\ (\bibinfo  {publisher} {Cambridge University Press},\ \bibinfo {address} {Cambridge},\ \bibinfo {year} {2023})\BibitemShut {NoStop}%
\bibitem [{SM()}]{SM}%
  \BibitemOpen
  \href@noop {} {}\bibinfo {note} {See Supplemental Material for the pyrochlore lattice conventions, the gauge mean-field spinon Hamiltonian, the charge-charge response function and its treatment of damping, the long-wavelength spinon plasmon dispersion, and the linear tetrahedron method used for Brillouin-zone integration.}\BibitemShut {Stop}%
\bibitem [{\citenamefont {Lee}\ \emph {et~al.}(2012)\citenamefont {Lee}, \citenamefont {Onoda},\ and\ \citenamefont {Balents}}]{lee2012}%
  \BibitemOpen
  \bibfield  {author} {\bibinfo {author} {\bibfnamefont {S.}~\bibnamefont {Lee}}, \bibinfo {author} {\bibfnamefont {S.}~\bibnamefont {Onoda}},\ and\ \bibinfo {author} {\bibfnamefont {L.}~\bibnamefont {Balents}},\ }\bibfield  {title} {\bibinfo {title} {Generic quantum spin ice},\ }\href {https://doi.org/10.1103/PhysRevB.86.104412} {\bibfield  {journal} {\bibinfo  {journal} {Phys. Rev. B}\ }\textbf {\bibinfo {volume} {86}},\ \bibinfo {pages} {104412} (\bibinfo {year} {2012})}\BibitemShut {NoStop}%
\bibitem [{\citenamefont {Desrochers}\ \emph {et~al.}(2023)\citenamefont {Desrochers}, \citenamefont {Chern},\ and\ \citenamefont {Kim}}]{desrochers2023}%
  \BibitemOpen
  \bibfield  {author} {\bibinfo {author} {\bibfnamefont {F.}~\bibnamefont {Desrochers}}, \bibinfo {author} {\bibfnamefont {L.~E.}\ \bibnamefont {Chern}},\ and\ \bibinfo {author} {\bibfnamefont {Y.~B.}\ \bibnamefont {Kim}},\ }\bibfield  {title} {\bibinfo {title} {Symmetry fractionalization in the gauge mean-field theory of quantum spin ice},\ }\href {https://doi.org/10.1103/PhysRevB.107.064404} {\bibfield  {journal} {\bibinfo  {journal} {Phys. Rev. B}\ }\textbf {\bibinfo {volume} {107}},\ \bibinfo {pages} {064404} (\bibinfo {year} {2023})}\BibitemShut {NoStop}%
\bibitem [{\citenamefont {Provost}\ and\ \citenamefont {Vallee}(1980)}]{provost1980}%
  \BibitemOpen
  \bibfield  {author} {\bibinfo {author} {\bibfnamefont {J.~P.}\ \bibnamefont {Provost}}\ and\ \bibinfo {author} {\bibfnamefont {G.}~\bibnamefont {Vallee}},\ }\bibfield  {title} {\bibinfo {title} {Riemannian structure on manifolds of quantum states},\ }\href {https://doi.org/10.1007/BF02193559} {\bibfield  {journal} {\bibinfo  {journal} {Commun. Math. Phys.}\ }\textbf {\bibinfo {volume} {76}},\ \bibinfo {pages} {289} (\bibinfo {year} {1980})}\BibitemShut {NoStop}%
\bibitem [{\citenamefont {Abedinpour}\ \emph {et~al.}(2011)\citenamefont {Abedinpour}, \citenamefont {Vignale}, \citenamefont {Principi}, \citenamefont {Polini}, \citenamefont {Tse},\ and\ \citenamefont {MacDonald}}]{Abedinpour2011}%
  \BibitemOpen
  \bibfield  {author} {\bibinfo {author} {\bibfnamefont {S.~H.}\ \bibnamefont {Abedinpour}}, \bibinfo {author} {\bibfnamefont {G.}~\bibnamefont {Vignale}}, \bibinfo {author} {\bibfnamefont {A.}~\bibnamefont {Principi}}, \bibinfo {author} {\bibfnamefont {M.}~\bibnamefont {Polini}}, \bibinfo {author} {\bibfnamefont {W.-K.}\ \bibnamefont {Tse}},\ and\ \bibinfo {author} {\bibfnamefont {A.~H.}\ \bibnamefont {MacDonald}},\ }\bibfield  {title} {\bibinfo {title} {{Drude} weight, plasmon dispersion, and ac conductivity in doped graphene sheets},\ }\href {https://doi.org/10.1103/PhysRevB.84.045429} {\bibfield  {journal} {\bibinfo  {journal} {Phys. Rev. B}\ }\textbf {\bibinfo {volume} {84}},\ \bibinfo {pages} {045429} (\bibinfo {year} {2011})}\BibitemShut {NoStop}%
\bibitem [{\citenamefont {Lefran{\c{c}}ois}\ \emph {et~al.}(2017)\citenamefont {Lefran{\c{c}}ois}, \citenamefont {Cathelin}, \citenamefont {Lhotel}, \citenamefont {Robert}, \citenamefont {Lejay}, \citenamefont {Colin}, \citenamefont {Canals}, \citenamefont {Damay}, \citenamefont {Ollivier}, \citenamefont {F{\aa}k}, \citenamefont {Chapon}, \citenamefont {Ballou},\ and\ \citenamefont {Simonet}}]{Lefrancois2017}%
  \BibitemOpen
  \bibfield  {author} {\bibinfo {author} {\bibfnamefont {E.}~\bibnamefont {Lefran{\c{c}}ois}}, \bibinfo {author} {\bibfnamefont {V.}~\bibnamefont {Cathelin}}, \bibinfo {author} {\bibfnamefont {E.}~\bibnamefont {Lhotel}}, \bibinfo {author} {\bibfnamefont {J.}~\bibnamefont {Robert}}, \bibinfo {author} {\bibfnamefont {P.}~\bibnamefont {Lejay}}, \bibinfo {author} {\bibfnamefont {C.~V.}\ \bibnamefont {Colin}}, \bibinfo {author} {\bibfnamefont {B.}~\bibnamefont {Canals}}, \bibinfo {author} {\bibfnamefont {F.}~\bibnamefont {Damay}}, \bibinfo {author} {\bibfnamefont {J.}~\bibnamefont {Ollivier}}, \bibinfo {author} {\bibfnamefont {B.}~\bibnamefont {F{\aa}k}}, \bibinfo {author} {\bibfnamefont {L.~C.}\ \bibnamefont {Chapon}}, \bibinfo {author} {\bibfnamefont {R.}~\bibnamefont {Ballou}},\ and\ \bibinfo {author} {\bibfnamefont {V.}~\bibnamefont {Simonet}},\ }\bibfield  {title} {\bibinfo {title} {Fragmentation in spin ice from magnetic charge injection},\ }\href {https://doi.org/10.1038/s41467-017-00277-1} {\bibfield
  {journal} {\bibinfo  {journal} {Nat. Commun.}\ }\textbf {\bibinfo {volume} {8}},\ \bibinfo {pages} {209} (\bibinfo {year} {2017})}\BibitemShut {NoStop}%
\bibitem [{\citenamefont {Hermele}\ \emph {et~al.}(2004)\citenamefont {Hermele}, \citenamefont {Fisher},\ and\ \citenamefont {Balents}}]{hermele2004}%
  \BibitemOpen
  \bibfield  {author} {\bibinfo {author} {\bibfnamefont {M.}~\bibnamefont {Hermele}}, \bibinfo {author} {\bibfnamefont {M.~P.~A.}\ \bibnamefont {Fisher}},\ and\ \bibinfo {author} {\bibfnamefont {L.}~\bibnamefont {Balents}},\ }\bibfield  {title} {\bibinfo {title} {Pyrochlore photons: The {$U(1)$} spin liquid in a {$S=\frac{1}{2}$} three-dimensional frustrated magnet},\ }\href {https://doi.org/10.1103/PhysRevB.69.064404} {\bibfield  {journal} {\bibinfo  {journal} {Phys. Rev. B}\ }\textbf {\bibinfo {volume} {69}},\ \bibinfo {pages} {064404} (\bibinfo {year} {2004})}\BibitemShut {NoStop}%
\bibitem [{\citenamefont {van~der Sar}\ \emph {et~al.}(2015)\citenamefont {van~der Sar}, \citenamefont {Casola}, \citenamefont {Walsworth},\ and\ \citenamefont {Yacoby}}]{vanderSar2015}%
  \BibitemOpen
  \bibfield  {author} {\bibinfo {author} {\bibfnamefont {T.}~\bibnamefont {van~der Sar}}, \bibinfo {author} {\bibfnamefont {F.}~\bibnamefont {Casola}}, \bibinfo {author} {\bibfnamefont {R.}~\bibnamefont {Walsworth}},\ and\ \bibinfo {author} {\bibfnamefont {A.}~\bibnamefont {Yacoby}},\ }\bibfield  {title} {\bibinfo {title} {Nanometre-scale probing of spin waves using single-electron spins},\ }\href {https://doi.org/10.1038/ncomms8886} {\bibfield  {journal} {\bibinfo  {journal} {Nat. Commun.}\ }\textbf {\bibinfo {volume} {6}},\ \bibinfo {pages} {7886} (\bibinfo {year} {2015})}\BibitemShut {NoStop}%
\bibitem [{\citenamefont {Casola}\ \emph {et~al.}(2018)\citenamefont {Casola}, \citenamefont {van~der Sar},\ and\ \citenamefont {Yacoby}}]{Casola2018}%
  \BibitemOpen
  \bibfield  {author} {\bibinfo {author} {\bibfnamefont {F.}~\bibnamefont {Casola}}, \bibinfo {author} {\bibfnamefont {T.}~\bibnamefont {van~der Sar}},\ and\ \bibinfo {author} {\bibfnamefont {A.}~\bibnamefont {Yacoby}},\ }\bibfield  {title} {\bibinfo {title} {Probing condensed matter physics with magnetometry based on nitrogen-vacancy centres in diamond},\ }\href {https://doi.org/10.1038/natrevmats.2017.88} {\bibfield  {journal} {\bibinfo  {journal} {Nat. Rev. Mater.}\ }\textbf {\bibinfo {volume} {3}},\ \bibinfo {pages} {17088} (\bibinfo {year} {2018})}\BibitemShut {NoStop}%
\bibitem [{\citenamefont {Lan}\ \emph {et~al.}(2025)\citenamefont {Lan}, \citenamefont {Liu}, \citenamefont {Wang}, \citenamefont {Xia}, \citenamefont {Xu}, \citenamefont {Guo}, \citenamefont {Zhang}, \citenamefont {He}, \citenamefont {Li}, \citenamefont {Wan}, \citenamefont {Bauer}, \citenamefont {Yan}, \citenamefont {Liu}, \citenamefont {Pan}, \citenamefont {Han},\ and\ \citenamefont {Yu}}]{Lan2025}%
  \BibitemOpen
  \bibfield  {author} {\bibinfo {author} {\bibfnamefont {G.}~\bibnamefont {Lan}}, \bibinfo {author} {\bibfnamefont {K.-Y.}\ \bibnamefont {Liu}}, \bibinfo {author} {\bibfnamefont {Z.}~\bibnamefont {Wang}}, \bibinfo {author} {\bibfnamefont {F.}~\bibnamefont {Xia}}, \bibinfo {author} {\bibfnamefont {H.}~\bibnamefont {Xu}}, \bibinfo {author} {\bibfnamefont {T.}~\bibnamefont {Guo}}, \bibinfo {author} {\bibfnamefont {Y.}~\bibnamefont {Zhang}}, \bibinfo {author} {\bibfnamefont {B.}~\bibnamefont {He}}, \bibinfo {author} {\bibfnamefont {J.}~\bibnamefont {Li}}, \bibinfo {author} {\bibfnamefont {C.}~\bibnamefont {Wan}}, \bibinfo {author} {\bibfnamefont {G.~E.~W.}\ \bibnamefont {Bauer}}, \bibinfo {author} {\bibfnamefont {P.}~\bibnamefont {Yan}}, \bibinfo {author} {\bibfnamefont {G.-Q.}\ \bibnamefont {Liu}}, \bibinfo {author} {\bibfnamefont {X.-Y.}\ \bibnamefont {Pan}}, \bibinfo {author} {\bibfnamefont {X.}~\bibnamefont {Han}},\ and\ \bibinfo {author} {\bibfnamefont {G.}~\bibnamefont {Yu}},\ }\bibfield  {title} {\bibinfo
  {title} {Coherent harmonic generation of magnons in spin textures},\ }\href {https://doi.org/10.1038/s41467-025-56558-7} {\bibfield  {journal} {\bibinfo  {journal} {Nat. Commun.}\ }\textbf {\bibinfo {volume} {16}},\ \bibinfo {pages} {1178} (\bibinfo {year} {2025})}\BibitemShut {NoStop}%
\bibitem [{\citenamefont {Chowdhury}\ \emph {et~al.}(2026)\citenamefont {Chowdhury}, \citenamefont {Jung}, \citenamefont {La~Spina}, \citenamefont {Bartasyte}, \citenamefont {Margueron},\ and\ \citenamefont {Atulasimha}}]{Chowdhury2026}%
  \BibitemOpen
  \bibfield  {author} {\bibinfo {author} {\bibfnamefont {M.~F.~F.}\ \bibnamefont {Chowdhury}}, \bibinfo {author} {\bibfnamefont {A.}~\bibnamefont {Jung}}, \bibinfo {author} {\bibfnamefont {L.}~\bibnamefont {La~Spina}}, \bibinfo {author} {\bibfnamefont {A.}~\bibnamefont {Bartasyte}}, \bibinfo {author} {\bibfnamefont {S.}~\bibnamefont {Margueron}},\ and\ \bibinfo {author} {\bibfnamefont {J.}~\bibnamefont {Atulasimha}},\ }\bibfield  {title} {\bibinfo {title} {Coherent quantum control of nitrogen vacancy spin with nanoscale magnets},\ }\href {https://doi.org/10.1038/s41467-026-73087-z} {\bibfield  {journal} {\bibinfo  {journal} {Nat. Commun.}\ }\textbf {\bibinfo {volume} {17}},\ \bibinfo {pages} {6385} (\bibinfo {year} {2026})}\BibitemShut {NoStop}%
\bibitem [{\citenamefont {Sala}\ \emph {et~al.}(2012)\citenamefont {Sala}, \citenamefont {Castelnovo}, \citenamefont {Moessner}, \citenamefont {Sondhi}, \citenamefont {Kitagawa}, \citenamefont {Takigawa}, \citenamefont {Higashinaka},\ and\ \citenamefont {Maeno}}]{sala2012}%
  \BibitemOpen
  \bibfield  {author} {\bibinfo {author} {\bibfnamefont {G.}~\bibnamefont {Sala}}, \bibinfo {author} {\bibfnamefont {C.}~\bibnamefont {Castelnovo}}, \bibinfo {author} {\bibfnamefont {R.}~\bibnamefont {Moessner}}, \bibinfo {author} {\bibfnamefont {S.~L.}\ \bibnamefont {Sondhi}}, \bibinfo {author} {\bibfnamefont {K.}~\bibnamefont {Kitagawa}}, \bibinfo {author} {\bibfnamefont {M.}~\bibnamefont {Takigawa}}, \bibinfo {author} {\bibfnamefont {R.}~\bibnamefont {Higashinaka}},\ and\ \bibinfo {author} {\bibfnamefont {Y.}~\bibnamefont {Maeno}},\ }\bibfield  {title} {\bibinfo {title} {Magnetic {Coulomb} fields of monopoles in spin ice and their signatures in the internal field distribution},\ }\href {https://doi.org/10.1103/PhysRevLett.108.217203} {\bibfield  {journal} {\bibinfo  {journal} {Phys. Rev. Lett.}\ }\textbf {\bibinfo {volume} {108}},\ \bibinfo {pages} {217203} (\bibinfo {year} {2012})}\BibitemShut {NoStop}%
\bibitem [{\citenamefont {Gao}\ \emph {et~al.}(2026)\citenamefont {Gao}, \citenamefont {Nagaosa}, \citenamefont {Ni},\ and\ \citenamefont {Xu}}]{gao2026}%
  \BibitemOpen
  \bibfield  {author} {\bibinfo {author} {\bibfnamefont {A.}~\bibnamefont {Gao}}, \bibinfo {author} {\bibfnamefont {N.}~\bibnamefont {Nagaosa}}, \bibinfo {author} {\bibfnamefont {N.}~\bibnamefont {Ni}},\ and\ \bibinfo {author} {\bibfnamefont {S.-Y.}\ \bibnamefont {Xu}},\ }\bibfield  {title} {\bibinfo {title} {Quantum geometry phenomena in condensed matter systems},\ }\href {https://doi.org/10.1103/f78t-ky69} {\bibfield  {journal} {\bibinfo  {journal} {Rev. Mod. Phys.}\ }\textbf {\bibinfo {volume} {98}},\ \bibinfo {pages} {035005} (\bibinfo {year} {2026})}\BibitemShut {NoStop}%
\end{thebibliography}

\begin{thebibliography}{8}%
\makeatletter
\providecommand \@ifxundefined [1]{%
 \@ifx{#1\undefined}
}%
\providecommand \@ifnum [1]{%
 \ifnum #1\expandafter \@firstoftwo
 \else \expandafter \@secondoftwo
 \fi
}%
\providecommand \@ifx [1]{%
 \ifx #1\expandafter \@firstoftwo
 \else \expandafter \@secondoftwo
 \fi
}%
\providecommand \natexlab [1]{#1}%
\providecommand \enquote  [1]{``#1''}%
\providecommand \bibnamefont  [1]{#1}%
\providecommand \bibfnamefont [1]{#1}%
\providecommand \citenamefont [1]{#1}%
\providecommand \href@noop [0]{\@secondoftwo}%
\providecommand \href [0]{\begingroup \@sanitize@url \@href}%
\providecommand \@href[1]{\@@startlink{#1}\@@href}%
\providecommand \@@href[1]{\endgroup#1\@@endlink}%
\providecommand \@sanitize@url [0]{\catcode `\\12\catcode `\$12\catcode `\&12\catcode `\#12\catcode `\^12\catcode `\_12\catcode `\%12\relax}%
\providecommand \@@startlink[1]{}%
\providecommand \@@endlink[0]{}%
\providecommand \url  [0]{\begingroup\@sanitize@url \@url }%
\providecommand \@url [1]{\endgroup\@href {#1}{\urlprefix }}%
\providecommand \urlprefix  [0]{URL }%
\providecommand \Eprint [0]{\href }%
\providecommand \doibase [0]{https://doi.org/}%
\providecommand \selectlanguage [0]{\@gobble}%
\providecommand \bibinfo  [0]{\@secondoftwo}%
\providecommand \bibfield  [0]{\@secondoftwo}%
\providecommand \translation [1]{[#1]}%
\providecommand \BibitemOpen [0]{}%
\providecommand \bibitemStop [0]{}%
\providecommand \bibitemNoStop [0]{.\EOS\space}%
\providecommand \EOS [0]{\spacefactor3000\relax}%
\providecommand \BibitemShut  [1]{\csname bibitem#1\endcsname}%
\let\auto@bib@innerbib\@empty
\bibitem [{\citenamefont {Savary}\ and\ \citenamefont {Balents}(2012)}]{balents2011}%
  \BibitemOpen
  \bibfield  {author} {\bibinfo {author} {\bibfnamefont {L.}~\bibnamefont {Savary}}\ and\ \bibinfo {author} {\bibfnamefont {L.}~\bibnamefont {Balents}},\ }\bibfield  {title} {\bibinfo {title} {{Coulombic} quantum liquids in spin-$1/2$ pyrochlores},\ }\href {https://doi.org/10.1103/PhysRevLett.108.037202} {\bibfield  {journal} {\bibinfo  {journal} {Phys. Rev. Lett.}\ }\textbf {\bibinfo {volume} {108}},\ \bibinfo {pages} {037202} (\bibinfo {year} {2012})}\BibitemShut {NoStop}%
\bibitem [{\citenamefont {Udagawa}\ and\ \citenamefont {Jaubert}(2021)}]{udagawa2021}%
  \BibitemOpen
  \bibinfo {editor} {\bibfnamefont {M.}~\bibnamefont {Udagawa}}\ and\ \bibinfo {editor} {\bibfnamefont {L.}~\bibnamefont {Jaubert}},\ eds.,\ \href {https://doi.org/10.1007/978-3-030-70860-3} {\emph {\bibinfo {title} {Spin Ice}}},\ \bibinfo {series} {Springer Series in Solid-State Sciences}, Vol.\ \bibinfo {volume} {197}\ (\bibinfo  {publisher} {Springer},\ \bibinfo {address} {Cham},\ \bibinfo {year} {2021})\BibitemShut {NoStop}%
\bibitem [{\citenamefont {Desrochers}\ \emph {et~al.}(2023)\citenamefont {Desrochers}, \citenamefont {Chern},\ and\ \citenamefont {Kim}}]{desrochers2023}%
  \BibitemOpen
  \bibfield  {author} {\bibinfo {author} {\bibfnamefont {F.}~\bibnamefont {Desrochers}}, \bibinfo {author} {\bibfnamefont {L.~E.}\ \bibnamefont {Chern}},\ and\ \bibinfo {author} {\bibfnamefont {Y.~B.}\ \bibnamefont {Kim}},\ }\bibfield  {title} {\bibinfo {title} {Symmetry fractionalization in the gauge mean-field theory of quantum spin ice},\ }\href {https://doi.org/10.1103/PhysRevB.107.064404} {\bibfield  {journal} {\bibinfo  {journal} {Phys. Rev. B}\ }\textbf {\bibinfo {volume} {107}},\ \bibinfo {pages} {064404} (\bibinfo {year} {2023})}\BibitemShut {NoStop}%
\bibitem [{\citenamefont {Castelnovo}\ \emph {et~al.}(2011)\citenamefont {Castelnovo}, \citenamefont {Moessner},\ and\ \citenamefont {Sondhi}}]{castelnovo2011}%
  \BibitemOpen
  \bibfield  {author} {\bibinfo {author} {\bibfnamefont {C.}~\bibnamefont {Castelnovo}}, \bibinfo {author} {\bibfnamefont {R.}~\bibnamefont {Moessner}},\ and\ \bibinfo {author} {\bibfnamefont {S.~L.}\ \bibnamefont {Sondhi}},\ }\bibfield  {title} {\bibinfo {title} {{Debye}-{H{\"u}ckel} theory for spin ice at low temperature},\ }\href {https://doi.org/10.1103/PhysRevB.84.144435} {\bibfield  {journal} {\bibinfo  {journal} {Phys. Rev. B}\ }\textbf {\bibinfo {volume} {84}},\ \bibinfo {pages} {144435} (\bibinfo {year} {2011})}\BibitemShut {NoStop}%
\bibitem [{\citenamefont {Savary}\ and\ \citenamefont {Balents}(2013)}]{balents2013}%
  \BibitemOpen
  \bibfield  {author} {\bibinfo {author} {\bibfnamefont {L.}~\bibnamefont {Savary}}\ and\ \bibinfo {author} {\bibfnamefont {L.}~\bibnamefont {Balents}},\ }\bibfield  {title} {\bibinfo {title} {Spin liquid regimes at nonzero temperature in quantum spin ice},\ }\href {https://doi.org/10.1103/PhysRevB.87.205130} {\bibfield  {journal} {\bibinfo  {journal} {Phys. Rev. B}\ }\textbf {\bibinfo {volume} {87}},\ \bibinfo {pages} {205130} (\bibinfo {year} {2013})}\BibitemShut {NoStop}%
\bibitem [{\citenamefont {Lee}\ \emph {et~al.}(2012)\citenamefont {Lee}, \citenamefont {Onoda},\ and\ \citenamefont {Balents}}]{lee2012}%
  \BibitemOpen
  \bibfield  {author} {\bibinfo {author} {\bibfnamefont {S.}~\bibnamefont {Lee}}, \bibinfo {author} {\bibfnamefont {S.}~\bibnamefont {Onoda}},\ and\ \bibinfo {author} {\bibfnamefont {L.}~\bibnamefont {Balents}},\ }\bibfield  {title} {\bibinfo {title} {Generic quantum spin ice},\ }\href {https://doi.org/10.1103/PhysRevB.86.104412} {\bibfield  {journal} {\bibinfo  {journal} {Phys. Rev. B}\ }\textbf {\bibinfo {volume} {86}},\ \bibinfo {pages} {104412} (\bibinfo {year} {2012})}\BibitemShut {NoStop}%
\bibitem [{\citenamefont {Giuliani}\ and\ \citenamefont {Vignale}(2005)}]{giuliani2005}%
  \BibitemOpen
  \bibfield  {author} {\bibinfo {author} {\bibfnamefont {G.~F.}\ \bibnamefont {Giuliani}}\ and\ \bibinfo {author} {\bibfnamefont {G.}~\bibnamefont {Vignale}},\ }\href {https://doi.org/10.1017/CBO9780511619915} {\emph {\bibinfo {title} {Quantum Theory of the Electron Liquid}}}\ (\bibinfo  {publisher} {Cambridge University Press},\ \bibinfo {address} {Cambridge},\ \bibinfo {year} {2005})\BibitemShut {NoStop}%
\bibitem [{\citenamefont {Bl{\"o}chl}\ \emph {et~al.}(1994)\citenamefont {Bl{\"o}chl}, \citenamefont {Jepsen},\ and\ \citenamefont {Andersen}}]{blochl1994}%
  \BibitemOpen
  \bibfield  {author} {\bibinfo {author} {\bibfnamefont {P.~E.}\ \bibnamefont {Bl{\"o}chl}}, \bibinfo {author} {\bibfnamefont {O.}~\bibnamefont {Jepsen}},\ and\ \bibinfo {author} {\bibfnamefont {O.~K.}\ \bibnamefont {Andersen}},\ }\bibfield  {title} {\bibinfo {title} {Improved tetrahedron method for {Brillouin}-zone integrations},\ }\href {https://doi.org/10.1103/PhysRevB.49.16223} {\bibfield  {journal} {\bibinfo  {journal} {Phys. Rev. B}\ }\textbf {\bibinfo {volume} {49}},\ \bibinfo {pages} {16223} (\bibinfo {year} {1994})}\BibitemShut {NoStop}%
\end{thebibliography}
\end{document}